\documentclass[11pt]{article}

\usepackage{amsmath,amssymb,amsthm,amsfonts}
\usepackage{mathrsfs}
\usepackage{mathdots}
\usepackage{cancel}
\usepackage{enumerate}
\usepackage{booktabs}
\usepackage{xcolor}
\definecolor{darkgreen}{rgb}{0.0, 0.5, 0.0}
\usepackage{hyperref}
\hypersetup{
  final,
  citecolor = darkgreen,
    colorlinks=true,
    linkcolor=blue,
    filecolor=magenta,      
    urlcolor=cyan
}
\usepackage{tikz}
\usetikzlibrary{arrows.meta}
\usepackage{pgfplots}

\makeatletter
\@twosidetrue
\@mparswitchtrue
\def\ds@draft{\overfullrule 5pt}
\makeatother

\theoremstyle{plain}
\newtheorem{theorem}{Theorem}[section]
\newtheorem{lemma}{Lemma}[section]
\newtheorem{proposition}{Proposition}[section]
\newtheorem{corollary}[theorem]{Corollary}

\theoremstyle{definition}
\newtheorem{definition}{Definition}[section]
\newtheorem{assumption}{Assumption}[section]

\theoremstyle{remark}
\newtheorem{remark}{Remark}[section]

\usepackage{./notation}

\graphicspath{{./figures/}}

\title{Data-driven Characterization of \\ Multivariable LTI System Zeros}

\author{
  \parbox{\textwidth}{\centering
    Mohammad~Amin~Sheikhi\thanks{These authors contributed equally to this work. \\ The authors are with Delft University of Technology, The Netherlands ({\{m.a.sheikhi,\,g.gleizer, and t.keviczky\}@tudelft.nl}) and the University of Toronto, Canada ({p.mohajerinesfahani@utoronto.ca}).}, Gabriel~de~Albuquerque~Gleizer\footnotemark[1], Peyman~Mohajerin~Esfahani, and Tam\'as~Keviczky
  }
}

\date{December 15, 2026}

\begin{document}

\maketitle

\begin{abstract}
This paper investigates the zero structure of multivariable linear time-invariant systems, with particular emphasis on data-driven characterization. The zero structure is studied through a finite-horizon output-zeroing problem formulated in terms of the null space of the data equation, which naturally arises in data-driven control and estimation. Drawing on classical results from multivariable system theory and geometric control theory, we establish connections between this null space, system zeros, and structural properties such as invertibility. Fundamental invariant subspaces provide the theoretical foundation for the analysis, while connections to other system descriptions are also examined. The main findings hold for general non-minimal and degenerate systems with arbitrary input--output dimensions. Furthermore, leveraging this characterization, we develop a data-driven method for computing system zeros and the associated output-zeroing input sequences directly from input--output measurements for left-invertible systems. Illustrative numerical examples evaluate the proposed method in the presence of noise and compare its performance with existing approaches.
\end{abstract}

\section{Introduction}
\label{sec:introduction}
Despite having been studied extensively for decades, the zero structure of linear multivariable systems remains of interest owing to its relevance to many modern systems and control problems. These include disturbance decoupling \cite{liu2021adaptive}, model matching \cite{sassano2019model}, performance limitations in tracking and feedback control \cite{zhang2025optimal}, non-interacting control \cite{kuvcera2020decoupling}, estimation problems (e.g., unknown-input reconstruction \cite{ansari2019deadbeat,shi2022data}), as well as fault diagnosis \cite{wan2016data,conte2022fault,sheikhi2026faultsurvey} and cybersecurity \cite{pasqualetti2013attack}. The theory of system zeros encompasses a variety of (not necessarily equivalent) definitions and characterizations formulated under different perspectives and system representations. For historical accounts and discussions, see the surveys in \cite{macfarlane1976poles,schrader1989research}.

The presence of zeros is associated with the \emph{output-zeroing problem} \cite{karcanias1979output,tokarzewski2000zeros}, which is to find non-trivial pairs of initial conditions and input trajectories leading to an identically zero output. Any solution to this problem is referred to as a zero direction, whereas the zero dynamics describe the internal state trajectories of the system induced by such solutions \cite{isidori2013zero}. Through this connection, studying the output-zeroing problem provides insight into the underlying zero structure.

\textbf{Related literature.} The most well-accepted characterization of system zeros was provided in \cite{rosenbrock1970multivariabletheory} and relies on finding the complex values at which the so-called \emph{Rosenbrock system matrix} loses rank. In the case of zeros whose algebraic multiplicities exceed their geometric multiplicities, the generalized eigenvalue-type problem in \cite{karcanias1979output} enables computing all zero directions. On this basis, numerical approaches for zero computation are proposed in \cite{emami1982computation,delgado2024computing}, requiring the exact knowledge of the system matrices.

In parallel, the output-zeroing problem was addressed using controlled invariant and reachability subspaces within the framework of geometric control theory \cite{wonham1974geometric,basile1992geometric}. It has been shown that the zero directions span the maximal output-nulling controlled invariant and reachability subspaces of the state space, where the number of invariant zeros, counting algebraic multiplicities, is related to the dimensions of these subspaces \cite{anderson1975outputnulling,antsaklis1980maximal,aling1984nine}. These subspaces can be computed using model-based recursive subspace operations \cite{anderson1975outputnulling,basile1992geometric,trentelman2002control,moore1978computation} or nonrecursive methods \cite{padula2021eigenstructure,ntogramatzidis2024new}.

More recently, the discrete-time output-zeroing problem has been characterized in terms of the null space of the extended observability and the block Toeplitz matrix of the Markov parameters \cite{palanthandalam2009subspace}. This characterization becomes apparent by expressing the output data equation over a finite horizon and is hereafter referred to as the \emph{data equation approach}. Unlike the previous approaches, the corresponding zeroing problem in the data equation approach requires the output to remain identically zero only over a finite horizon. Therefore, it represents a weaker form of the output-zeroing problem, which we refer to as the \emph{restricted output-zeroing problem}.

This restricted problem is especially relevant in data-driven control and estimation, where only a finite amount of input--output data is available. For instance, in behavioral system theory, trajectories are typically considered over finite time intervals, and both direct methods based on the fundamental lemma \cite{markovsky2021behavioral} and indirect methods based on subspace identification \cite{van1994n4sid,verhaegen2007filtering}---such as data-enabled predictive control \cite{coulson2019data} and subspace predictive control \cite{favoreel1999spc}---
rely on the data equation. Likewise, unknown-input estimation and perfect tracking consider a similar setting, where the input can be reconstructed with a finite delay provided that the system is invertible \cite{palanthandalam2009subspace,kirtikar2011inputreconst}. In fault diagnosis, the null space of the data equation determines fault detectability \cite{chen1996design,sheikhi2025ddfi}, whereas in cybersecurity, zero dynamic attacks exploit this null space to manipulate the underlying state while being undetected \cite{pasqualetti2013attack}. Hence, the data equation approach concerns a broad class of modern systems and control problems.

This paper adopts the data equation characterization, focusing on solutions to the restricted output-nulling problem, whose connection with the classical system-theoretic results, e.g., \cite{karcanias1979output,schrader1989research,aling1984nine}, remains largely unexplored. In particular, the connection between the null space of the output data equation and the complete system zero structure is not yet fully understood. To the best of our knowledge, \cite{sanjeevini2020countingzeros} is the first to analyze it, linking the dimension of this null space to that of the maximal output-nulling controlled invariant subspace. However, the result is limited to left-invertible systems with a minimal realization, for which transmission and invariant zeros coincide. A complete characterization based on the null space of the data equation is still lacking in the literature, particularly for non-minimal systems with arbitrary input and output dimensions. Furthermore, it remains unclear whether the complete zero structure beyond transmission zeros can be directly recovered from this null space.

Direct computation of system zeros and zero directions from input--output data has also received limited attention. A recent work in \cite{celi2022data} presents a data-driven method for computing fundamental invariant subspaces from multiple input--state--output trajectories collected through separate experiments. Nevertheless, the proposed method requires access to the initial and final states of every experiment, which are often unavailable in data-driven applications. Besides, the method is restricted to systems with a zero feedthrough matrix. Hence, the direct computation of invariant subspaces, system zeros, and the corresponding zero directions from input--output data is still an open problem.

\textbf{Contributions.} This paper aims at a complete characterization of the restricted output-nulling problem in connection to the system zero structure and other system-theoretic properties. The provided treatment extends the state of the art to general non-minimal and degenerate systems with arbitrary numbers of inputs and outputs. The main contributions can be summarized as follows:
\begin{itemize}
    \item {\bf Output-zeroing characterization:} Theorem~\ref{thm:OT}, which shows that, with sufficiently large horizon $L$, the dimension of input set that solves the restricted output-nulling problem is the sum of the number of output-nulling zeros and $L$ times the degree of input redundancy \cite{kreiss2021input}. This result relies on consolidated characterizations of invariant subspaces in terms of extended observability, reachability, and Markov parameter matrices (Proposition~\ref{prop:subspaces_toeplitz} and Lemma~\ref{lem:kerT}).
    \item {\bf Input redundancy:} A direct data-driven method for computing the degree of input redundancy in general systems through rank inspection (Proposition~\ref{prop:uyperp dim}).
    \item {\bf Finite-zero input:} The notion of finite-zero input (Definition~\ref{def:fzero_input}) characterizing solutions to the restricted output-zeroing problem that can be extended beyond the horizon $L$ while keeping the output at zero, as well as the subspace characterization of the set of finite-zero inputs (Theorem~\ref{thm:u0_OT}).
    \item {\bf Zeros computation algorithm:} A direct data-driven algorithm for computing system zeros and the corresponding output-zeroing input sequences in left-invertible systems from a single input--output trajectory (Theorem~\ref{thm:dd_zeros}). One of its advantages is not needing the correct state-space dimension as an input.
\end{itemize}
For clarity of exposition, several established definitions from the classical literature are refined and adapted to our setting. Lastly, we provide applications of the theoretical findings and the proposed approach to fault discernibility, input reconstruction, zero estimation, and input redundancy detection. Numerical simulations are conducted in the presence of noise. The results demonstrate that our approach achieves significantly better performance against the conventional two-step method, which applies model-based techniques to an identified system.

\textbf{Organization.} The remainder of this paper is organized as follows. Section~\ref{sec:preliminaries} introduces the necessary background on system zeros, structural properties, and geometric notions. The main theoretical results are then presented in two parts. Section~\ref{sec:output-zeroing-problem} formulates the output-zeroing problem and characterizes the dimension of its solution space by establishing connections to the system zeros structure. Section~\ref{sec:data-driven-computation} develops a data-driven method for computing system zeros and the associated output-zeroing input sequences directly from data. The main proofs are provided in Appendix~\ref{apx:proofs}. Section~\ref{sec:numerical-examples} illustrates the application of the theoretical developments on fault diagnosis and presents numerical studies for validation. Finally, Section~\ref{sec:conclusion} concludes the paper.

\textbf{Notation.} Throughout this paper, $\Rbb$, $\Cbb$, $\Zbb_{\geq 0}$, and $\Zbb_{>0}$ denote the sets of real, complex, non-negative integers, and strictly positive integers, respectively. The symbol $\ident_n$ shows the identity matrix of size $n$. Given a matrix $\Mm$, let $\sigma(\Mm)$, $\rho(\Mm)$, $\Mm^{\tran}$, $\rank\Mm$, $\ker\Mm$, and $\im\Mm$ denote its spectrum, spectral radius, transpose, rank, null space, and column space, respectively. Let $\Mm^{\mathrm{ker}}$ represent any matrix whose columns form a basis for the null space of $\Mm$, i.e., $\im{\Mm^{\mathrm{ker}}}=\ker{\Mm}$. The normal rank of a polynomial or transfer-function matrix in $\q$, denoted by $\nrank{(\cdot)}$, is its maximal rank over all values of $\q$. The dimension of a linear subspace $\Zs$ is denoted by $\dim\Zs$. The orthogonal complement of $\Zs \subseteq \Rbb^n$ is denoted by $\Zs^\perp$. For subspaces $\Ws \subseteq \Zs,$ we abuse the notation of quotient by writing $\Zs/\Ws$ to refer to the orthocomplementation $\Zs \cap \Ws^\perp$. For a linear mapping $\Mm:\Xs\to\Ys$, not necessarily invertible, and a subspace $\Zs\subseteq\Ys$, the preimage of $\Zs$ under $\Mm$ is defined by $\preim[\Zs]{\Mm}\coloneqq\{\xv\in\Xs\mid\Mm\xv\in\Zs\}$, whereas $\Mm^{-1}$ denotes the ordinary matrix inverse whenever it exists, unless followed by a set; when $\Mm$ is invertible, both operations coincide. If $\Mm:\Xs\to\Xs$ and the subspace $\Zs\subseteq\Xs$ is $\Mm$-invariant, then $\Mm|_\Zs$ denotes the restriction of $\Mm$ to $\Zs$, that is, $\Mm|_\Zs:\Zs\to\Zs$. Let $\Vs\subseteq\Xs$ be an output-nulling controlled invariant subspace (see Section~\ref{sec:preliminaries}). A matrix $\Fm\in\mathscr{F}(\Vs)$ is called a friend of $\Vs$, where $\mathscr{F}(\Vs)\coloneqq \{\Fm\mid (\Am+\Bm\Fm)\Vs\subseteq \Vs\subseteq \ker{(\Cm+\Dm\Fm)}\}$. Given a signal $\vv(t)$, the notation $\vv_{[i,j]}\coloneqq\mx{\vv^{\tran}(i) &\cdots &\vv^{\tran}(j)}^{\tran}$, with $i\leq j$, represents the column vector formed by stacking its values over the time interval $[i,\,j]$.

\section{Preliminaries}\label{sec:preliminaries}
A general discrete-time finite-dimensional linear time-invariant system $\Sigma$ is governed by the following state-space representation
\begin{equation}\label{eq:general-LTI-ss}
	\Sigma:\quad\begin{aligned}
		\xv(t+1) &= \Am \xv(t)+\Bm \uv(t)\,, \\
		\yv(t) &=\Cm \xv(t)+\Dm \uv(t)\,,
	\end{aligned}
\end{equation}
where $t\in\Zbb_{\geq 0}$, $\xv(t)\in\Xs=\Rbb^{\nx}$, $\uv(t)\in\Us=\Rbb^{\nup}$, and $\yv(t)\in\Ys=\Rbb^{\ny}$ represent the time index, the system states, the control inputs, and the measured outputs, respectively. The matrices $\Am\in\Rbb^{\nx \times \nx}$, $\Bm\in\Rbb^{\nx \times \nup}$, $\Cm\in\Rbb^{\ny \times \nx}$, and $\Dm\in\Rbb^{\ny \times \nup}$ define the linear mappings $\Am:\Xs\rightarrow\Xs$, $\Bm:\Us\rightarrow\Xs$, $\Cm:\Xs\rightarrow\Ys$, and $\Dm:\Us\rightarrow\Ys$, respectively. These form a state-space realization of the dynamical system, which is not necessarily reachable or observable, and yield the transfer function $\Gm(\q)$ as
\begin{equation*}
    \Gm(\q)\coloneqq \Dm + \Cm(\q\ident_\nx - \Am)^{-1}\Bm\,
\end{equation*}
in which $\q\in\Cbb$. The corresponding Markov parameters are defined by
\begin{equation*}
	\Mm_i=\begin{cases}
		\Dm & i=0\,,\\
		\Cm\Am^{i-1}\Bm & i>0\,,
	\end{cases}
\end{equation*}
and the (Rosenbrock) system matrix has the form
\begin{equation*}
    \Pm(\q)\coloneqq \mx{
        \q\ident_\nx-\Am &-\Bm \\
        \Cm &\Dm}\,.
\end{equation*}
The quadruple $(\Am_\mathrm{m}, \Bm_\mathrm{m}, \Cm_\mathrm{m}, \Dm_\mathrm{m})$ denotes the minimal realization of $\Sigma$. Using the Kalman canonical decomposition, it can be shown that the transfer function $\Gm(\q)$ and Markov parameters $\Mm_i$ are uniquely determined and invariant under the choice of state-space realization. The dual system is denoted by $\Sigma^\tran$, with the state-space realization $(\Am^\tran,\Cm^\tran,\Bm^\tran,\Dm^\tran)$ and transfer function $\Gm^\tran(\q)$. Unless stated otherwise, all subspaces introduced in the following refer to the system $\Sigma$. As an example, a subspace $\Vs\subseteq\Xs$ is associated with the system $\Sigma$, whereas $\Vs(\Sigma^\tran)$ corresponds to the dual system $\Sigma^\tran$.

\subsection{System Properties from a Geometrical Perspective}
This subsection leverages geometric control theory, as established in \cite{wonham1970decoupling,wonham1974geometric,basile1992geometric,trentelman2002control}, to characterize the fundamental structural properties of $\Sigma$. The geometric notions summarized herein form the theoretical basis for the subsequent results presented in this paper.

(i) The \emph{output-nulling} subspace $\Zs\subseteq\Xs$ is defined as
    \begin{align*}
        \Zs \coloneqq&\{\xv\in\Xs \mid \text{there exists }\uv\in\Us\text{ such that } \Cm\xv+\Dm\uv=\zero\} = \Cm^{-1}\im\Dm\,.
    \end{align*}

(ii) A subspace $\Vs\subseteq \Xs$ is called an \emph{output-nulling controlled invariant subspace} if, for all $\xv(0) \in \Vs$, there exists an input sequence $\{\uv(t)\}_{t \geq 0}$ such that $\yv(t) = \zero$ for all $t \geq 0$. Equivalently, the following inclusion holds:
\begin{equation}\label{eq:outputnulling-controlled-invariant-subspace}
    \mx{\Am \\ \Cm} \Vs \subseteq \mx{\ident_{\nx} \\ \zero} \Vs + \im{\mx{\Bm \\ \Dm}}\,.
\end{equation}
The maximal output-nulling invariant subspace, denoted by $\Vs^\bstar$, is the supremum of all subspaces $\Vs$ satisfying \eqref{eq:outputnulling-controlled-invariant-subspace}. For a given $k\in\Zbb_{\geq 0}$, the notation $\Vs_k$ is used for the finite-time counterpart, in which the requirement $\yv(t)=\zero$ is imposed only for $t\in[0,k]$ (see \cite[Lemma~1]{anderson1975outputnulling}).

(iii) A subspace $\Ss\subseteq\Xs$ is called an \emph{input-containing conditioned invariant subspace} if, for all $\xv(k)\in\Ss$ at some finite time $k\in\Zbb_{>0}$, there exists an input sequence $\{\uv(t)\}_{t\in [0,k-1]}$ such that $\xv(k)$ is reachable from the origin while $\yv(t) = \zero$ for all $t \in [0,k-1]$. Equivalently, $\Ss$ satisfies \cite[Theorem~8.19]{trentelman2002control}%
\begin{equation}\label{eq:inputcontaining-conditioned-invariant-subspace}
\mx{\Am &\Bm}\big((\Ss \times \Us) \cap \ker{[\Cm \quad \Dm]}\big)\subseteq \Ss\,.
\end{equation} %
The minimal input-containing conditioned invariant subspace, denoted by $\Ss^\bstar$, is the infimal $\Ss$ satisfying \eqref{eq:inputcontaining-conditioned-invariant-subspace}.

(iv) The subspace $\Rs^\bstar\subseteq\Xs$ is defined as the \emph{maximal output-nulling reachable subspace} from the origin if and only if it satisfies the relation $\Rs^\bstar = \Vs^\bstar \cap \Ss^\bstar$.

(v) The sum of maximal reachable and controlled invariant output-nulling subspaces $\Ns^\bstar \coloneqq \Vs^\bstar + \Ss^\bstar = \Vs^\bstar + \Ss^\bstar/\Rs^\bstar$ can be interpreted in discrete-time as the set of all states that can either be reached or controlled while keeping the output zero.\footnote{In continuous-time, $\Ns^\bstar$ has been called \emph{distributionally weakly unobservable subspace} due to the connection to impulsive inputs, see \cite[Chap.~8]{trentelman2002control}}. 

\begin{remark}\label{rmk:dualexpression-Sstar}
    The smallest space $\Ss^\bstar$ satisfying \eqref{eq:inputcontaining-conditioned-invariant-subspace} is a dual space of $\Vs^\bstar$ in the following way. Let $\Sigma^\tran$ be the dual system. Then $\Ss^\bstar = \big(\Vs^\bstar(\Sigma^\tran)\big)^\perp$ \cite[Theorem 8.20]{trentelman2002control}, which gives
    \begin{equation}\label{eq:sstar_dual_vstar}
            \mx{\Am^\tran \\ \Bm^\tran} \Ss^\perp \subseteq \mx{\ident_{\nx} \\ \zero} \Ss^\perp + \im{\mx{\Cm^\tran \\ \Dm^\tran}}\,.
    \end{equation}
    A rigorous proof for \eqref{eq:sstar_dual_vstar} is provided in Appendix~\ref{apx:duality-between-subspaces}.
\end{remark}

Next, we examine the system properties using rank conditions and the fundamental invariant subspaces.
\begin{definition}[System degeneracy]\label{dfn:system-degenracy}
    A system~$\Sigma$ is said to be \emph{degenerate} if the following rank condition holds:
    \begin{equation*}
        \nrank{\Pm(\q)} < n_x + \min\{\nup, \ny\}\,;
    \end{equation*}
    otherwise, the system is said to be \emph{non-degenerate}.
\end{definition}

\begin{definition}[System invertibility]\label{dfn:system-invertibility}
    A system $\Sigma$ with the transfer function $\Gm(\q)$ is \emph{left-invertible} (respectively, \emph{right-invertible}) if there exists a proper transfer function $\Gm^+(\q)$ and a delay $\tau\in\Zbb_{\geq 0}$ such that $\Gm^+(\q)\Gm(\q)=\q^{-\tau}\ident_{\nup}$ (respectively, $\Gm(\q)\Gm^+(\q)=\q^{-\tau}\ident_{\ny}$) for almost all $\q\in\Cbb$. The system is said to be \emph{invertible} if it is both left-invertible and right-invertible.
\end{definition}

Related to degeneracy and left-invertibility is the notion of input redundancy, whose definition we borrow from \cite{kreiss2021input}:

\begin{definition}[Input redundancy]\label{dfn:inputredundancy}
    System $\Sigma$ is said to be \emph{input-redundant} if there exists an output $\yv : \Zbb_{\geq 0} \to \Ys$ that can be produced by at least two distinct input sequences for some $\xv(0).$ The \emph{degree of input redundancy} of $\Sigma$ is denoted by $\nu \coloneqq \dim(\preim{\Bm}\Vs^\bstar \cap \ker\Dm)$ \cite{kreiss2021input}.
\end{definition}

As shown in \cite[Theorem 3.1]{kreiss2021input}, a system is left-invertible if and only if $\nu = 0,$ i.e., the system is \emph{not} input-redundant.

The normal ranks of $\Pm(\q)$ and $\Gm(\q)$, system invertibility, and system degeneracy are closely interrelated. These connections are formalized in a proposition, the proof of which relies on the following lemma:
\begin{lemma}[{\cite[Proposition~16.10.3]{bernstein2018scalar}}]\label{lem:normalrank-Rosenbrock}
    The following identities hold for any system $\Sigma$:
    \begin{align*}
        \rank\Pm(\q) &= \nx + \rank{\Gm(\q)};\quad \forall \q\in\Cbb\backslash\sigma(\Am)\,, \\
        \nrank\Pm(\q) &= \nx + \nrank{\Gm(\q)}\,.
    \end{align*}
\end{lemma}

\begin{proposition}[Invertibility \& non-degeneracy]\label{prop:invertibility}
    The following statements are equivalent:
	\begin{enumerate}
    \renewcommand{\labelenumi}{(\roman{enumi})}
		\item $\Sigma$ is (left/right) invertible.
        \item $\nrank{\Gm(\q)}=\min{\{\nup,\ny\}}$.
		\item $\Sigma$ is non-degenerate.
        \item At least one of the following holds:
            \begin{enumerate}
            \item[(a)] $\Vs^\bstar \cap \Bm\ker\Dm = \Rs^\bstar = \{\zero\}$ and $\rank \mx{\Bm \\ \Dm} = \nup$ (left-invertibility);
            \item[(b)] $\Ss^\bstar + \preim{\Cm}\im\Dm = \Ss^\bstar + \Vs^\bstar = \Xs$ and $\rank \mx{\Cm & \Dm} = \ny$ (right-invertibility).
            \end{enumerate}
	\end{enumerate}
\end{proposition}
\begin{proof}
    The equivalence of statements (i)--(iii) follows from \cite[Theorem~2]{davison1974properties} and Lemma~\ref{lem:normalrank-Rosenbrock}. See \cite[Theorems~8.26 and 8.27]{trentelman2002control} for the proof of (i) $\iff$ (iv).
\end{proof}

\subsection{System Zeros}
In what follows, we introduce a series of definitions concerning the conventional types of zeros associated with a general system $\Sigma$. The main results will be developed based on these definitions.

Let $\q_0\in\Cbb$ be a complex scalar. With respect to $\Sigma$, $\q_0$ is called:
\begin{enumerate}
\renewcommand{\labelenumi}{(\alph{enumi})}
\renewcommand{\theenumi}{(\alph{enumi})}
    \item \label{item:invariant-zero} an \emph{invariant zero} if $\rank{\Pm(\q_0)}<\nrank{\Pm(\q)}$;
    \item \label{item:transmission-zero} a \emph{finite transmission zero} if it is an invariant zero of a minimal realization of $\Sigma$. Equivalently, $\rank{\Gm(\q_0)}< \nrank{\Gm(\q)}$ provided that $\q_0\notin \sigma(\Am_\mathrm{m})$;
    \item \label{item:infinite-zero} an \emph{infinite transmission zero} if $\rank{\lim_{\q_0\to \infty}{\Gm(\q_0)}}<\nrank{\Gm(\q)}$;
    \item \label{item:input-decoupling-zero} an \emph{input-decoupling zero} if $\rank{\mx{\Am-\q_0\ident  &\Bm}}<\nrank{\mx{\Am-\q\ident &\Bm}}$;
    \item \label{item:output-decoupling-zero} an \emph{output-decoupling zero} if $\rank{\mx{\Am-\q_0\ident \\ \Cm}}<\nrank{\mx{\Am-\q\ident \\ \Cm}}$;
    \item \label{item:input-output-decoupling-zero} an \emph{input-output-decoupling zero} if it is an output-decoupling zero that disappears after eliminating the input-decoupling zeros according to the procedure prescribed in \cite[pp. 60--63]{rosenbrock1970multivariabletheory};
    \item \label{item:system-zero} a \emph{system zero} if it is a zero of the greatest common divisor (GCD) of all nonzero minors of order $\nx+k$ of $\Pm(\q)$ containing its first $\nx$ rows and columns, where $k$ is the largest integer for which such a minor exists.
\end{enumerate}

If $\Sigma$ is non-degenerate, then $k = \min(\nup,\ny)$ in definition~\ref{item:system-zero}. Otherwise, it admits additional polynomial solutions to the kernel or co-range (left-kernel) of $\Gm(\q).$ The minimal indices of polynomial bases for the kernel (resp.~co-range) of $\Gm(\q)$ are called \emph{kernel indices} (resp.~\emph{co-range indices}).

We denote by $\zeta$ the number of finite invariant zeros, counting algebraic multiplicities, and by $\zeta_\infty$ the number of infinite zeros, defined as the algebraic multiplicity of the transmission zero at $\q=0$ of $\Gm(1/\q)$.

Zeros of a multivariable system characterize combinations of inputs and state trajectories that lead to a zero output (which we call hereafter \emph{output-nulling zeros}) or to state modes that cannot be influenced by the inputs. In this work, we consider kernel indices to be output-nulling zeros, as they become invariant zeros via a \emph{squaring-down} operation (see, e.g., \cite{ntogramatzidis2014robust}). Aling and Schumacher \cite{aling1984nine} thoroughly described the different zeros of LTI systems and their relation with the invariant subspaces $\Cs, \unobsv, \Vs^\bstar, \Ss^\bstar$, where $\Cs$ and $\unobsv$ denote, respectively, the reachable and unobservable subspaces to be defined in Section~\ref{sec:output-zeroing-problem}. These relations are summarized in a lattice diagram in Fig.~\ref{fig:total-aling-diagram} (Left), originally presented in \cite[Figure~4]{aling1984nine}, hereafter called Aling--Schumacher diagram. We summarize the most important relations for this work in the following theorem:
\begin{theorem}[Output-nulling zero count]\label{thm:zero_count_invariant_subspaces}
    For any system $\Sigma$,
    \begin{enumerate}
    \renewcommand{\labelenumi}{(\alph{enumi})}
    \renewcommand{\theenumi}{(\alph{enumi})}
        \item the number of zeros at infinity, counting algebraic multiplicity, is $\dim(\Ss^\bstar/\Rs^\bstar)$;
        \item the number of finite invariant zeros, counting algebraic multiplicity, is $\dim(\Vs^\bstar/\Rs^\bstar)$;
        \item the total number of output-nulling zeros is given by $\dim(\Ns^\bstar).$
    \end{enumerate}
\end{theorem}
\begin{proof}
See Appendix~\ref{prf:zero_count_invariant_subspaces}.
\end{proof}

We are now in a position to formally state the output-zeroing problem and characterize its solutions in terms of the system-theoretic notions introduced so far.

\section{Output-Zeroing Problem}\label{sec:output-zeroing-problem}
First, a formal definition of the output-zeroing problem is provided within the established framework, after which the formulation is extended to a data-driven setting.

\begin{definition}(Output-zeroing problem)\label{dfn:output-zeroing}
    The output-zeroing problem is said to have a non-trivial solution if there exist an initial state $\xv(0)$ and an input sequence $\{\uv(t)\}_{t \geq 0}$, not both identically zero, such that the resulting output satisfies $\yv(t) = \zero$ for all $t \geq 0$, i.e., $\yv(t) \equiv \zero$. It is called a \emph{restricted} output-zeroing problem if the condition $\yv(t) = \zero$ is required only on the finite time interval $t\in[t_1, t_2]$ for some $t_1, t_2 \in \Zbb_{\geq 0}$ with $t_1\leq t_2$.
\end{definition}

Without loss of generality, consider the $L$-long time interval $[0, L-1]$ for which the system data equation is given by
\begin{equation}\label{eq:data-equation}
    \yv_{[0,L-1]} = \exobsv \xv(0) + \toep \uv_{[0,L-1]}\,,
\end{equation}
where the extended observability matrix $\exobsv$ and the block-Toeplitz matrix $\toep$ are defined~as
\begin{equation*}
	\begin{split}
		&\exobsv\coloneqq \mx{
			\Cm \\ \Cm\Am \\ \vdots \\ \Cm\Am^{L-1}}\,, \quad\toep \coloneqq \mx{
			\Mm_0 &\zero &\cdots &\zero \\
			\Mm_1 &\Mm_0 &\ddots &\vdots \\
			\vdots &\ddots &\ddots &\zero \\
			\Mm_{L-1} &\cdots &\Mm_1 &\Mm_0
		}\,.
	\end{split}
\end{equation*}
Moreover, the following state reachability data equation will be useful:
\begin{equation}\label{eq:state-reachability}
    \xv(L) = \Am^L\xv(0) + \exctrb \uv_{[0,L-1]}\,
\end{equation}
where $\exctrb \coloneqq \mx{\Am^{L-1}\Bm &\cdots& \Am\Bm & \Bm}$. From the data equations, the reachable and unobservable subspaces are given by $\Cs=\im\exctrb$ and $\unobsv=\ker\exobsv$ for a sufficient large $L$, respectively.
\begin{lemma}\label{lem:sufficient-L-for-observability-reachability}
    Let $L>\dim\Zs$ and $M>\dim\Zs(\Sigma^\tran)$. Then,
    \begin{align*}
        \ker{\exobsv} &=\ker{\exobsv[\nx]}=\unobsv\,,\\
        \im{\exctrb[M]} &= \im{\exctrb[\nx]}=\Cs\,.
    \end{align*}
    Consequently, $\rank{\exobsv} =\nx-\dim{\unobsv}$ and $\rank{\exctrb[M]} = \dim{\Cs}$.
\end{lemma}
\begin{proof}
    See Appendix~\ref{prf:sufficient-L-for-observability-reachability}.
\end{proof}
\begin{remark}
    In the proof of Lemma~\ref{lem:sufficient-L-for-observability-reachability}, the condition $\unobsv_i = \unobsv_{i+1}$ also implies $\unobsv_i$ is $\Am$-invariant. To verify, we must show $\Am\unobsv_i\subseteq\unobsv_i$. Indeed, $\unobsv_{i+1} = \unobsv_0\cap\preim{\Am}\unobsv_{i}\implies \unobsv_{i} = \unobsv_0\cap\preim{\Am}\unobsv_{i}$, since $\unobsv_i = \unobsv_{i+1}$. This further implies $\unobsv_i \subseteq \preim{\Am}\unobsv_i\implies \Am\unobsv_i \subseteq \Am(\preim{\Am}\unobsv_i)\subseteq \unobsv_i$.
\end{remark}
\begin{remark}
    It is worth mentioning that Lemma~\ref{lem:sufficient-L-for-observability-reachability} exploits the geometry of the output-zeroing problem to establish a new sufficient condition on the horizon $L$ for retrieving the observable and reachable subspaces. If $\dim{\Zs}$ of either $\Sigma$ or $\Sigma^\tran$ is strictly less than $\nx-1$, the proposed condition is less conservative than the conventional worst-case bound given by the system order $\nx$. In particular, $\dim{\Zs}<\nx$ only when $\im{\Cm}\nsubseteq\im{\Dm}$.
\end{remark}

The null space of $\mx{\exobsv &\toep}$ is closely related to the restricted output-zeroing problem. To see this, we show that every element of the null space of $\mx{\exobsv \;\toep}$ results in an identically zero output over a finite $L$-step time window, and that the converse also holds.
\begin{proposition}\label{prop:null-OT-outputzeroing}
    Let $L \in \Zbb_{\geq 0}$, $\xvbar\in\Xs$ and $\uvbar\in\Us^{L}$. Define $\xv(0)=\xvbar$ and $\uv_{[0,L-1]}=\uvbar$. Then, for all $t \in [0,\,L-1]$, $\yv(t) = 0$ if and only if $\mx{\xvbar \\ \uvbar} \in \ker{\mx{\exobsv \; \toep}}$.
\end{proposition}
\begin{proof}
    The result follows immediately from the definition of the null space and the data equation~\eqref{eq:data-equation}.
\end{proof}
Any pair $(\xvbar,\uvbar)\in\Xs \times \Us^L$, with $L\in\Zbb_{\geq 0}$, satisfying Proposition~\ref{prop:null-OT-outputzeroing} is referred to as an \emph{output-zeroing direction}. In light of this relationship, addressing the output-zeroing problem in data-driven settings primarily involves characterizing the null space of $\mx{\exobsv &\toep}$ through the structural and frequency properties of the system. For this purpose, we resort to the geometric and system-theoretic notions introduced in Section~\ref{sec:preliminaries}. The matrices $\exobsv$ and $\toep$ are fundamental components of subspace identification methods and data-driven solutions to linear systems and control problems \cite{pasqualetti2013attack,van1994n4sid,verhaegen2007filtering,coulson2019data,sheikhi2025ddfi}.

As shown in \cite[Theorem~7.12]{trentelman2002control}, the finite-time invariant subspace $\Vs_k$ admits a recurrence relation, leading to the following result:
\begin{lemma}\label{lem:finite-time-invariance}
    There exists $k_0 \leq \dim\Zs\leq\nx$ such that, for all $k \geq k_0$, $\Vs_{k_0} = \Vs_k = \Vs^\bstar$.
\end{lemma}

\begin{lemma}\label{lem:OT-Vstar}
    Let $L \in \Zbb_{\geq 0}$ with $L>\dim\Zs$. Then $\xvbar \in \Vs^\bstar$ if and only if there exists $\uvbar \in \Us^{L}$ such that $(\xvbar, \uvbar) \in \ker \mx{\exobsv & \toep}$.
\end{lemma}
\begin{proof}
See Appendix~\ref{prf:OT-Vstar}.
\end{proof}

\begin{remark}
    In light of Lemmas~\ref{lem:finite-time-invariance} and \ref{lem:OT-Vstar}, one can compute $\Vs^\bstar$ by computing\linebreak $\ker\mx{\exobsv[L>\dim{\Zs}] &\toep[L>\dim{\Zs}]}$ and projecting the resulting null space back onto the state space $\Xs$. This approach provides an alternative to the iterative algorithms typically proposed in the geometric control literature \cite{wonham1974geometric,basile1992geometric,trentelman2002control}. Furthermore, Lemma~\ref{lem:OT-Vstar} shows that a horizon of length at least $L = \dim \Zs+1$ is sufficient to uniquely determine $\Vs^\bstar$.
\end{remark}

\begin{lemma}\label{lem:dimOT-dimT-and-dimVstar}
    Let $L \in \Zbb_{\geq 0}$ with $L>\dim\Zs$. Then $\dim{(\ker{\mx{\exobsv &\toep}})}=\dim{\Vs^\bstar}+\dim{(\ker{\toep})}$.
\end{lemma}
\begin{proof}
See Appendix~\ref{prf:dimOT-dimT-and-dimVstar}.
\end{proof}
As a consequence of Lemma~\ref{lem:dimOT-dimT-and-dimVstar}, the following result can be obtained: 
\begin{lemma}\label{lem:dimVstar}
    Let $L \in \Zbb_{\geq 0}$ with $L> \dim{\Zs}$, then $\dim{\Vs^\bstar}=\dim{(\ker{\exobsv})}+\dim{(\im{\exobsv}\cap \im{\toep})}$.
\end{lemma}
\begin{proof}
    From \cite[Fact~3.14.15]{bernstein2018scalar}, we have 
    \begin{align*}
        \dim{(\ker{\mx{\exobsv &\toep}})}&=\dim{(\ker{\exobsv})}+\dim{(\ker{\toep})} 
        +\dim{(\im{\exobsv}\cap \im{\toep})}\,.
    \end{align*}
    The result then follows by substituting the identity with the one in Lemma~\ref{lem:dimOT-dimT-and-dimVstar}.
\end{proof}

The characterizations in Lemmas~\ref{lem:dimOT-dimT-and-dimVstar} and \ref{lem:dimVstar} are inherently linked to system zeros. Several intermediate theoretical results are needed to make this connection explicit. As a first step, the following lemma establishes a relation between the Toeplitz matrices of $\Sigma$ and its dual $\Sigma^\tran$.
\begin{lemma}\label{lem:transpose-toep}
Denote by $\toeptilde$ the block Toeplitz matrix corresponding to the transposed transfer function matrix $\Gm^\tran(\q)$. We have that 
\begin{equation}\label{eq:transpose-toep}
    \toep^\tran = \Pm_1\toeptilde\Pm_2,
\end{equation}
with suitable block-flipper matrices
\begin{equation*}
        \Pm_1 = \mx{\zero &{} &\ident_\nup \\ {} &\iddots &{} \\ \ident_\nup &{} &\zero }\,, \quad \Pm_2 = \mx{\zero &{} &\ident_\ny \\ {} &\iddots &{} \\ \ident_\ny &{} &\zero }.\,
\end{equation*}
Consequently, $\dim{(\ker{\toep^\tran})} = \dim{(\ker{\toeptilde})}$.
\end{lemma}
\begin{proof}
    The identity \eqref{eq:transpose-toep} holds by exploiting the block-Toeplitz structure of $\toep, \toeptilde$. Using this identity, we get 
    \[\toep^\tran\Pm_2 = \Pm_1\toeptilde \implies \ker(\toep^\tran\Pm_2) = \ker(\Pm_1\toeptilde) = \ker\toeptilde, \]
    by invertibility of the matrices $\Pm_1, \Pm_2$, which in turn gives the dimension equality.
\end{proof}

\begin{proposition}\label{prop:subspaces_toeplitz}
    Let $L > \dim\Zs$ and $M > \dim\Zs(\Sigma^\tran)$. Then, the following holds:
    \begin{equation}\label{eq:vstar_toep}
        \Vs^\bstar = \preim{\exobsv[]}_L\im{\toep},
    \end{equation}
    \begin{equation}\label{eq:sstar_toep}
        \Ss^\bstar = \exctrb[M] \ker{\toep[M]}.
    \end{equation}
\end{proposition}
\begin{proof}
    See Appendix~\ref{prf:subspaces_toeplitz}.
\end{proof}
\begin{remark}
    The expression~\eqref{eq:sstar_toep} also follows from \cite[Theorem 3.1]{ntogramatzidis2024new}, but proved with a different approach.
\end{remark}

\begin{corollary}\label{corol:kerO-subset-Vstar}
    For $L > \dim{\Zs}$ and $M > \dim\Zs(\Sigma^\tran)$, we have $\unobsv=\ker{\exobsv}\subseteq\Vs^\bstar$ and $\Ss^\bstar\subseteq\im{\exctrb[M]}$.
\end{corollary}
\begin{proof}
    The result is a direct consequence of Proposition~\ref{prop:subspaces_toeplitz} (see also \cite{aling1984nine}).
\end{proof}

\begin{assumption}\label{asmp:sufficient-horizon-L}
    The horizon $L\in\Zbb_{\geq 0}$ is chosen such that $L>\max{\{\dim\Zs,\, \dim\Zs(\Sigma^\tran)\}}$. 
\end{assumption}

To express $\dim{(\ker{\mx{\exobsv &\toep}})}$ in terms of system zeros, the following theorem is important.

\begin{lemma}\label{lem:kerT}
    Under Assumption~\ref{asmp:sufficient-horizon-L}, $\dim\ker\toep = \zeta_\infty + L\nu$, where $\nu$ denotes the degree of input redundancy as introduced in Definition~\ref{dfn:inputredundancy}. Moreover,
    \begin{equation*}
        \dim{\ker{\toep}}=\begin{cases}
            \zeta_\infty &\text{if }\Sigma \text{ is left-invertible}, \\
            \zeta_\infty + L(\nup-\ny) &\text{if }\Sigma \text{ is right-invertible}
        \end{cases}.
    \end{equation*}
\end{lemma}
\begin{proof}
See Appendix~\ref{prf:kerT}.
\end{proof}

\begin{remark}
    Note that \cite[Theorem~IV.8]{sanjeevini2020countingzeros} is stated for a minimal realization of $\Sigma$ with a full column rank transfer function matrix $\Gm(\q)$, i.e., a left-invertible system. In this sense, Lemma~\ref{lem:kerT} generalizes Theorem~IV.8 in \cite{sanjeevini2020countingzeros} to non-minimal systems that may be left-invertible, right-invertible, or both. Moreover, when $\nup>\ny$, the null space of $\toep$ contains additional basis vectors arising from its block structure, beyond those associated with zeros at infinity.
\end{remark}

We are now ready to state the main theorem connecting the null space of $\mx{\exobsv &\toep}$ to the system zero structure and other structural properties:
\begin{theorem}[Output-zeroing characterization]\label{thm:OT}
Under Assumption~\ref{asmp:sufficient-horizon-L}, \[\dim\ker\mx{\exobsv & \toep} = \dim\Ns^\bstar + L\nu.\] Moreover,
    \begin{align*}
        &\dim{\ker\mx{\exobsv & \toep}}=\\
        &\begin{cases}
            \zeta + \zeta_\infty &\text{if }\Sigma \text{ is left-invertible}, \\
            \dim\Ns^\bstar + L(\nup-\ny) &\text{if }\Sigma \text{ is right-invertible}.
        \end{cases}
    \end{align*}
\end{theorem}
\begin{proof}
    See Appendix~\ref{prf:OT}.
\end{proof}

\section{Data-Driven Computation}\label{sec:data-driven-computation}

In this section we use the previously established results to determine a formula for data-driven computation of invariant zeros from input-output data. For this, given $N$ data points of an arbitrary signal $\sv(k)$, define the family of block-Hankel matrices constructed as follows:
\begin{equation*}
    \hankel{S}{t,L,N}\coloneqq\mx{\sv(t) &\sv(t+1) &\cdots &\sv(t+N-L)\\
    \sv(t+1) &\sv(t+2) &\cdots &\sv(t+N-L+1)\\
     \vdots &\vdots &\ddots &\vdots\\
    \sv(t+L-1) &\sv(t+L) &\cdots &\sv(t+N-1)}.
\end{equation*}
Similarly, the state trajectory over an interval $[t_1, t_2]$ is gathered in the matrix $\Xm_{t_1,t_2}\coloneqq\mx{\xv(t_1) &\xv(t_1+1)&\cdots &\xv(t_2)}$. This gives the block-Hankel version of the data-equation \eqref{eq:data-equation}, i.e.,
\begin{equation}
    \label{eq:data-equation-hankel}
		\hankel{Y}{t,L,N} = \mx{\exobsv & \toep}\mx{\Xm_{t,t+N-L} \\ \hankel{U}{t,L,N}}.
\end{equation}

We shall refer to the first $N$ values of $\uv,\yv,\xv$ of a given system $\Sigma$ simply as \emph{data}, even though our results will not use state information. We require the standard notion of data informativity for system identification:
\begin{definition}[Informativity]
    The data is called \emph{$L$-informative} if the matrix
    \( \begin{bmatrix}
    \Xm_{0,N-L} \\ \hankel{U}{0,L,N}
\end{bmatrix} \)
is full row rank.
\end{definition}

The data is $L$-informative when, e.g., $(\Am,\Bm)$ in \eqref{eq:general-LTI-ss} is controllable and $\uv$ is persistently exciting (PE) of sufficiently high order \cite{willems2005PE}, provided $N$ and $L$ are appropriately chosen.

Under these conditions, all sequences of inputs and outputs \(\uv, \yv\) of an LTI system can be generated from a single trajectory by solving \(\begin{bmatrix} \hankel{U}{0,L,N} \\ \hankel{Y}{0,L,N} \end{bmatrix}\gv = \begin{bmatrix}\uv_{[t,t+L-1]} \\ \yv_{[t,t+L-1]}\end{bmatrix}.\) Therefore, in the data-driven case, the output zeroing problem can be solved without the need to identify the system, by computing $ \hankel{U}{0,L,N}\hankel{Y}{0,L,N}^{\mathrm{ker}}$. This provides a basis, in the input trajectory space, for all input sequences for which there exists an initial state giving \(\hankel{Y}{0,L,N} = \zero\). As we see next, $ \hankel{U}{0,L,N}\hankel{Y}{0,L,N}^{\mathrm{ker}}$ is connected to Theorem \ref{thm:OT}.

\begin{proposition}[Data-driven output-zeroing characterization]\label{prop:uyperp dim}
Let Assumption~\ref{asmp:sufficient-horizon-L} hold and the data be $L$-informative. Then
\[ \rank{(\hankel{U}{0,L,N}\hankel{Y}{0,L,N}^{\mathrm{ker}})} 
= \dim(\Ns^\bstar/\unobsv) + L\nu. \]
\end{proposition}
\begin{proof}
    See Appendix~\ref{prf:uyperp dim}.
\end{proof}

The subspace of solutions spanned by the standard restricted output-zeroing problem, $\ker\mx{\exobsv & \toep}$ may include inputs that are not necessarily extendable; that is, after applying one such input for $L$ steps, it might be impossible to find an input for after $L$ that holds a zero output. As an example, consider the simple scalar single-input single-output system $\Sigma = (0,1,1,0)$, the unit-delay. Picking $L=1$ gives $\ker\mx{\exobsv & \toep} = \im\mx{0 \\ 1}.$ From $x(0) = 0$ and $u(0)=1$, we get $x(1) = 1,$ from which it is impossible to obtain $y(1) = 0.$ Clearly, this input is associated with the system's zero at infinity.

To characterize these extendable inputs we use the following definition.

\begin{definition}[Finite-zero input sequence]\label{def:fzero_input}
    The sequence $\{\uv^{\mathrm{fz}}(t)\}_{t\geq 0},$ where $\uv^{\text{fz}}: \Zbb_{\geq 0} \to \Us$, is called a \emph{finite-zero input sequence} for system $\Sigma$ if there exists an initial state $\xv(0)$ such that $\yv(t) = \zero$ for all $t \geq 0$. The set of all finite-zero input sequences of $\Sigma$ is denoted by $\Us^{\mathrm{fz}}(\Sigma)$. The corresponding state trajectory satisfies $\xv(t) \in \Vs^\bstar$ for all $t \geq 0$ by maximality and controlled-invariance of $\Vs^\bstar$. 
\end{definition}

The following theorem characterizes all finite-zero input subsequences of length $L$, with $L$ satisfying Assumption~\ref{asmp:sufficient-horizon-L}, as a subspace, and provides a reason to call them finite-zero sequences. For this, let us use the following partitions and notations for $\toep[L+M]:$
\[ \toep[L+M] = \left[\begin{array}{c|c}\toep[L] & \zero \\ \exobsv[M]\exctrb & \toep[M]\end{array}\right] \eqqcolon \begin{bmatrix} \toep[L+M,L] &\begin{matrix}\zero \\ \toep[M]\end{matrix}\end{bmatrix}.\]

\begin{theorem}[Finite-zero input characterization]\label{thm:u0_OT}
    Let $L,M \in\Zbb_{\geq 0}$ satisfy the condition in Assumption~\ref{asmp:sufficient-horizon-L}. If $\{\uv^{\mathrm{fz}}(t)\}_{t\geq 0}$ is a finite-zero input sequence for $\Sigma$ then, for every $t\in\Zbb_{\geq 0}$,
    \begin{equation}\label{eq:u0}
        \uv^{\mathrm{fz}}_{[t,t+L-1]}\in\Us^\mathrm{fz}_L \coloneqq \preim{\toep[]}_{L+M,L}\im{\begin{bmatrix} \exobsv[L+M] & \begin{matrix}\zero \\ \toep[M]\end{matrix}\end{bmatrix}}.
    \end{equation}
    Additionally, $\Us^\mathrm{fz}_L$ is the subspace of all $L$-long subsequences of $\Us^\mathrm{fz}(\Sigma)$.
    Moreover,
    \begin{equation}\label{eq:dim-u0-general}
        \dim\Us^\mathrm{fz}_L =  \dim{(\Vs^\bstar/\unobsv)} + L\nu = \zeta + \dim{\Rs^\bstar} - \dim{\unobsv} + L\nu\,,
    \end{equation}
    and, in particular,
    \begin{equation}\label{eq:dim-u0}
        \begin{split}
            &\dim\Us^\mathrm{fz}_L =
            \begin{cases}
            \zeta - \dim{\unobsv} \hspace{3.8cm}\text{if }\Sigma \text{ is left-invertible}, \\
            \zeta + \dim{\Rs^\bstar} - \dim{\unobsv} + L(\nup-\ny) \text{ if } \Sigma \text{ is right-invertible}.
        \end{cases}
        \end{split}
    \end{equation}
\end{theorem}
\begin{proof}
    See Appendix~\ref{prf:u0_OT}.
\end{proof}

Under a stronger assumption, the necessary condition in Theorem~\ref{thm:u0_OT} becomes necessary and sufficient, as stated in the following proposition:
\begin{proposition}\label{prop:sufficiency-cond-for-thm:u0_OT}
    Under the assumptions of Theorem~\ref{thm:u0_OT}, with $L>\dim{\Zs}+1$, the sequence $\{\uv^{\mathrm{fz}}(t)\}_{t\geq 0}$ belongs to $\Us^{\mathrm{fz}}(\Sigma)$ if and only if, for every $t\in\Zbb_{\geq 0}$, $\uv^{\mathrm{fz}}_{[t,t+L-1]}\in\Us^\mathrm{fz}_L$.
\end{proposition}
\begin{proof}
    See Appendix~\ref{prf:sufficiency-cond-for-thm:u0_OT}
\end{proof}

By Theorem~\ref{thm:u0_OT}, the difference between the dimension of $\Us^\mathrm{fz}_L$, compared to the dimension of the general output nulling solution (Proposition \ref{prop:uyperp dim}) is precisely the number of zeros at infinity of $\Sigma$, hence the term ``finite-zero'' input. Theorem~\ref{thm:u0_OT} admits an input--output version as formulated next.

\begin{lemma}\label{lem:u0_UY}
    Let $L,M \in\Zbb_{\geq 0}$ satisfy the condition in Assumption~\ref{asmp:sufficient-horizon-L}, and let the data be $(L+M)$-informative. Then,
    \begin{equation}
        \im(\hankel{U}{0,L,N-M}\hankel{Y}{0,L+M,N}^{\mathrm{ker}}) 
        = \Us^\mathrm{fz}_L.
    \end{equation}
\end{lemma}
\begin{proof}
    See Appendix~\ref{prf:u0_UY}.
\end{proof}

\begin{figure}[tp]
    \centering
    \def\diamondangle{25}
\begin{tikzpicture}[
	every node/.style={inner sep=1.5pt},
	dot/.style={circle,fill,inner sep=1.2pt},
    >={Stealth[scale=1.0]}
	]

    \begin{scope}[scale=0.9]
        \node[dot] (R+ObarvC) at (0,2) {};
        \node[dot] (VvC)       at (0,3.5) {};
        \node[dot] (VvObar+C)  at (-2.25,4.5) {};
        \node[dot] (NvC)       at (2.25,4.5) {};
        \node (V)             at (-4.5,5.5) {$\Vs^\bstar$};
        \node[dot] (NvC+Obar)  at (0,5.5) {};
        \node (C)             at (4.5,5.5) {$\Cs$};
        \node (N)             at (-2.25,6.5) {$\Ns^\bstar$};
        \node[dot] (C+Obar)    at (2.25,6.5) {};
        \node[dot] (V+C)       at (0,7.5) {};
        \node (X)             at (0,9.5) {$\Xs$};
        \node (Xspace)        at (0.75,9.5) {$=\Rbb^\nx$};
    	
    	\draw (VvC)
    	--node [inner sep=1pt, fill=white, font=\small] {$\infty$} (NvC)
    	--node [inner sep=1pt, fill=white, font=\small] {i.o.d.} (NvC+Obar)
    	--node [inner sep=1pt, fill=white, font=\small] {c.i.} (C+Obar)
    	--node [inner sep=1pt, fill=white, font=\small] {i.d.inv.} (V+C)
    	--node [inner sep=1pt, fill=white, font=\small] {i.d.sys.} (X);
    	
    	\draw (VvC)
    	--node [inner sep=1pt, fill=white, font=\small] {i.o.d.} (VvObar+C)
    	--node [inner sep=1pt, fill=white, font=\small] {$\infty$} (NvC+Obar)
    	--node [inner sep=1pt, fill=white, font=\small] {i.d.inv.} (N)
    	--node [inner sep=1pt, fill=white, font=\small] {c.i.} (V+C);
        
        \draw (NvC)
        --node [inner sep=1pt, fill=white, font=\small] {c.i.} (C)
        --node [inner sep=1pt, fill=white, font=\small] {i.o.d.} (C+Obar);
        
    	\draw (VvObar+C)
    	--node [inner sep=1pt, fill=white, font=\small] {i.d.inv.} (V)
    	--node [inner sep=1pt, fill=white, font=\small] {$\infty$} (N);
    	
    	\node[anchor=west] at (C.east) {$=\im\exctrb$};
    	\node[anchor=east] at (V.west) {$\preim{\exobsv[]}_L\im\toep=$};

        \node (Z)             at (0,-2) {$\{\zero\}$};
        \node[dot] (ObarvS)    at (0,0) {};
        \node[dot] (ObarvC)    at (-2.25,1) {};
        \node (R)             at (2.25,1) {$\Rs^\bstar$};
        \node (Obar)          at (-4.5,2) {$\unobsv$};
        \node (S)             at (4.5,2) {$\Ss^\bstar$};
        \node[dot] (R+Obar)    at (-2.25,3) {};
        \node[dot] (S+ObarvC)  at (2.25,3) {};
        \node[dot] (S+Obar)    at (0,4) {};
    	
    	\draw (Z) --node [inner sep=1pt, fill=white, font=\small] {o.d.sys} (ObarvS)
    	--node [inner sep=1pt, fill=white, font=\small] {k.i.} (R)
    	--node [inner sep=1pt, fill=white, font=\small] {o.d.inv} (R+ObarvC)
    	--node [inner sep=1pt, fill=white, font=\small] {$\infty$} (S+ObarvC)
    	--node [inner sep=1pt, fill=white, font=\small] {i.o.d.} (S+Obar);
    	
    	\draw (ObarvS)
    	--node [inner sep=1pt, fill=white, font=\small] {o.d.inv} (ObarvC)
    	--node [inner sep=1pt, fill=white, font=\small] {k.i.} (R+ObarvC)
    	--node [inner sep=1pt, fill=white, font=\small] {i.o.d.} (R+Obar)
    	--node [inner sep=1pt, fill=white, font=\small] {$\infty$} (S+Obar);
    
        \draw (R)
        --node [inner sep=1pt, fill=white, font=\small] {$\infty$} (S)
        --node [inner sep=1pt, fill=white, font=\small] {o.d.inv.} (S+ObarvC);
    	
    	\draw (ObarvC)
    	--node [inner sep=1pt, fill=white, font=\small] {i.o.d.} (Obar)
    	--node [inner sep=1pt, fill=white, font=\small] {k.i.} (R+Obar);
    
        \draw (NvC+Obar) -- node [inner sep=1pt, fill=white, font=\small] {trm} (S+Obar);
        \draw (VvObar+C) -- node [inner sep=1pt, fill=white, font=\small] {trm} (R+Obar);
        \draw (NvC) -- node [inner sep=1pt, fill=white, font=\small] {trm} (S+ObarvC);
        \draw (VvC) -- node [inner sep=1pt, fill=white, font=\small] {trm} (R+ObarvC);

        \node[anchor=east] at (V.west) {$\preim{\exobsv[]}_L\im\toep=$};
        \node[anchor=east] at (Obar.west) {$\ker{\exobsv}=$};
        \node[anchor=west] at (C.east) {$=\im\exctrb$};
        \node[anchor=west] at (S.east) {$=\exctrb\ker\toep$};
    \end{scope}

    \begin{scope}[scale=0.8]
		\node [font=\small] (W1) at (-8,-5) {$\Ws_1$};
		\node [font=\small] (W1vW2)  at ([shift={(-\diamondangle:2.2cm)}]W1) {$\Ws_1 \cap  \Ws_2$};
		\node [font=\small] (W1+W2)  at ([shift={(\diamondangle:2.2cm)}]W1) {$\Ws_1 + \Ws_2$};
		\node [font=\small] (W2)  at ([shift={(\diamondangle:2.2cm)}]W1vW2) {$\Ws_2$};
		\node [font=\small] (Z) at ([shift={(0,-1.1)}]W1vW2) {$\{\zero\}$};
		\node [font=\small] (Rn) at ([shift={(0,1.1)}]W1+W2) {$\enspace\Rbb^n$};
		
		\draw[-] (Rn) -- (W1+W2.north);
		\draw[-] (W1vW2.south) -- (Z);
		\draw[-] (W1+W2.south west) -- (W1.north east);
		\draw[-] (W1.south east) -- (W1vW2.north west);
		\draw[-] (W1+W2.south east) -- (W2.north west);
		\draw[-] (W2.south west) -- (W1vW2.north east);
	\end{scope}
    \draw[-{Implies}, semithick, double, double distance=1.5pt] (2,-0.5cm) -- ++(1cm,-1cm)
    node[midway, sloped, above=5pt] {Observable $\Sigma$};
    
    \begin{scope}[xscale=0.9, yscale=0.9]
        \node (R)  at (5, -6cm) {$\Rs^\bstar$};
        \node (Z)  at ([shift={(0,-2)}]R) {$\{\zero\}$};
        \node (Unobsvspace) at ([shift={(-0.75,-1.93)}]R) {$\unobsv=$};
        \node (S)  at ([shift={(30:2cm)}]R) {$\Ss^\bstar$};
        \node[dot] (CvV) at ([shift={(150:2cm)}]R) {};
        \node (V) at ([shift={(150:4cm)}]R) {$\Vs^\bstar$};
        \node (N)  at ([shift={(30:2cm)}]V) {$\Ns^\bstar$};
        \node[dot] (NvC) at ([shift={(0,2)}]R) {};
        \node[dot] (N+C) at ([shift={(0,4)}]R) {};
        \node (C)  at ([shift={(0,2)}]S)  {$\Cs$};
        \node (X) at ([shift={(0,6)}]R) {$\Xs$};
        \node (Xspace) at ([shift={(0.75,6)}]R) {$=\Rbb^\nx$};
        
        \draw (Z) --node [inner sep=1pt, fill=white, font=\small] {k.i.} (R)
        --node [inner sep=1pt, fill=white, font=\small] {$\infty$} (S)
        --node [inner sep=1pt, fill=white, font=\small] {trm} (NvC)
        --node [inner sep=1pt, fill=white, font=\small] {c.i.} (C)
        --node [inner sep=1pt, fill=white, font=\small] {i.d.inv.} (N+C)
        --node [inner sep=1pt, fill=white, font=\small] {i.d.sys.} (X);
        
        \draw (R)
        --node [inner sep=1pt, fill=white, font=\small] {trm} (CvV)
        --node [inner sep=1pt, fill=white, font=\small] {$\infty$} (NvC)
        --node [inner sep=1pt, fill=white, font=\small] {i.d.inv.} (N)
        --node [inner sep=1pt, fill=white, font=\small] {c.i.} (N+C);
        
        \draw (CvV)
        --node [inner sep=1pt, fill=white, font=\small] {i.d.inv.} (V)
        --node [inner sep=1pt, fill=white, font=\small] {$\infty$} (N);
    \end{scope}

\end{tikzpicture}
    \caption{Middle: Lattice diagram of invariant subspaces from \cite{aling1984nine}, and their computation via Proposition \ref{prop:subspaces_toeplitz}. The acronyms and symbols i.d.sys., o.d.sys., c.i., k.i., i.o.d., i.d.inv., o.d.inv., trm, and $\infty$~respectively refer to input-decoupling system zeros that are not invariant, output-decoupling system zeros that are not invariant, co-range indices, kernel indices, input-output-decoupling invariant zeros, input-decoupling invariant zeros that are not i.o.d., output-decoupling invariant zeros that are not i.o.d., finite transmission zeros, and infinite transmission zeros. Bottom left: An example on how to read a subspace lattice diagram, where $\Ws_1$ and $\Ws_2$ are subspaces of $\Rbb^n$. Bottom right: The full lattice diagram reduced to observable systems.}
    \label{fig:total-aling-diagram}
\end{figure}
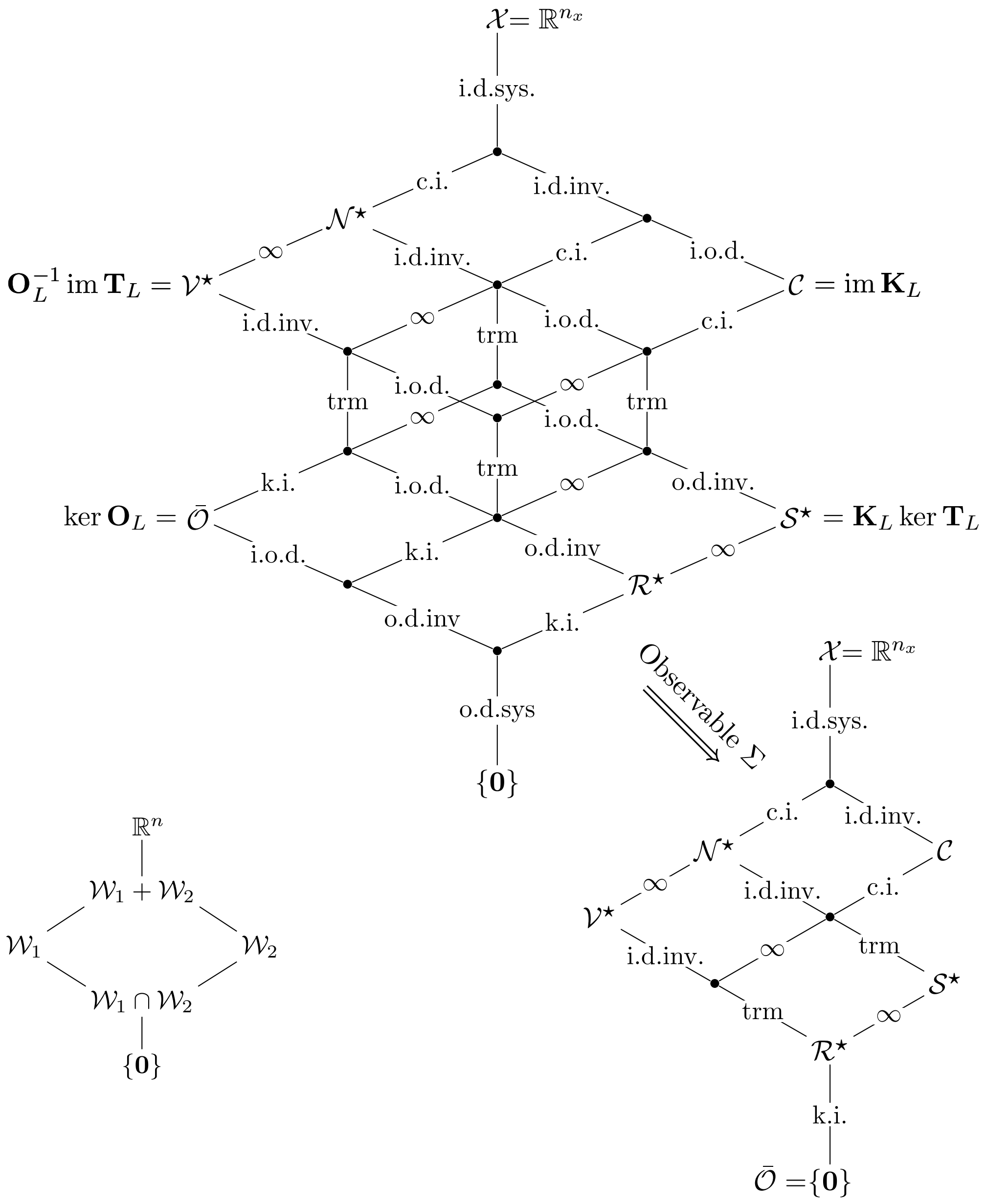

Since unobservable modes do not appear in the data, the zeros that are revealed with a data-driven approach exclude those related to unobservable modes: namely, the output-decoupling zeros and the input-output decoupling zeros. As a result, denote by $\zeta_{\text{o}} = \zeta-\dim{\unobsv}$ the number of such zeros counting algebraic multiplicities. This is also consistent with characterizations provided in Proposition~\ref{prop:uyperp dim} and Lemma~\ref{lem:u0_UY}. Fig.~\ref{fig:total-aling-diagram} (Right) shows the Aling--Schumacher diagram for observable systems, obtained by setting $\unobsv=\{\zero\}$, implying that the input--output data carry information up to the subspaces presented in Fig.~\ref{fig:total-aling-diagram} (Right).

The following lemma reveals a characterization of finite-zero inputs of left-invertible systems as the output of an autonomous system.

\begin{lemma}\label{lem:input-zero-autonomous}
    Let $\Sigma$ be left-invertible. Then, there exist matrices $\Cm_{\zeta_{\text{o}}}, \Am_{\zeta_{\text{o}}}$ such that $\uv^{\mathrm{fz}}:\Zbb_{\geq 0} \to \Us$ is a finite-zero input of $\Sigma$ if and only if $\uv^{\mathrm{fz}}(t) = \Cm_{\zeta_{\text{o}}}\Am_{\zeta_{\text{o}}}^t\zv$ for some $\zv \in \Rbb^{\zeta_{\text{o}}}$. Moreover, any such pair $(\Cm_{\zeta_{\text{o}}}, \Am_{\zeta_{\text{o}}})$ is observable and is such that $\sigma(\Am_{\zeta_{\text{o}}})$ is the multiset of invariant zeros of $\Sigma$ except for the output-decoupling zeros.
\end{lemma}
\begin{proof}
    See Appendix~\ref{prf:input-zero-autonomous}.
\end{proof}

Theorem~\ref{thm:u0_OT} and Lemmas \ref{lem:u0_UY}--\ref{lem:input-zero-autonomous} enable the following theorem on how to determine the finite invariant zeros of the system directly from input--output data in the case of left-invertible systems. Before stating it, let $\Um \in \Rbb^{L\nup \times p}$ be the basis for some subspace of $L$-long input sequences vertically concatenated as $\uv_{[0,L-1]} \in \im\Um$. We denote by $\Um_{[i]}$ its $i$-th block row (`zero-indexed', corresponding to rows $i\nup+1$ through $(i+1)\nup$) and by $\Um_{[i:j]}$ its submatrix comprised of all block rows from $i$ up to and including $j$.

\begin{theorem}[Data-drive invariant zeros computation]\label{thm:dd_zeros}
    Let $\Sigma$ be left-invertible. Suppose that $L,M \in\Zbb_{\geq 0}$ satisfy the condition in Assumption~\ref{asmp:sufficient-horizon-L} and the data be $(L+M+1)$-informative.
    Let $\Um$ be a full-column-rank basis for 
    $\hankel{U}{0,L+1,N-M}\ker{\hankel{Y}{0,L+M+1,N}}$. Then, there exists a unique matrix $\Am_{\zeta_{\text{o}}}$ satisfying $\Um_{[0:L-1]}\Am_{\zeta_{\text{o}}} = \Um_{[1:L]}$ such that, for any vector $\zv\in \Rbb^{\zeta_{\text{o}}}$, the sequence $\uv(t) = \Um_{[0]}\Am_{\zeta_{\text{o}}}^t\zv$ is an output-zeroing sequence for $\Sigma$. Moreover, the pair $(\Um_{[0]}, \Am_{\zeta_{\text{o}}})$ is observable, and $\sigma(\Am_{\zeta_{\text{o}}})$ is the multiset of finite invariant zeros of $\Sigma$, excluding the output-decoupling zeros.
\end{theorem}
\begin{proof}
    See Appendix~\ref{prf:dd_zeros}.
\end{proof}

\section{Numerical examples and applications\protect\footnotemark}\footnotetext{The examples here can be reproduced by using the code in \url{https://gitlab.tudelft.nl/ggleizer/dd-zeros.git}.}\label{sec:numerical-examples}
In this section, we examine implications of Theorem~\ref{thm:OT} for fault diagnosis, followed by an application of Theorem~\ref{thm:u0_OT} and Lemma~\ref{lem:input-zero-autonomous} to input reconstruction. Lastly, two numerical examples illustrate the main theoretical findings.

\subsection{Fault discernibility}
A direct implication of the developments in Section~\ref{sec:output-zeroing-problem}, particularly Theorem~\ref{thm:OT}, arises in fault diagnosis. In this context, fault discernibility characterizes the fundamental extent to which different faulty modes can be distinguished from the input--output behavior. For simplicity, neglect the control input and suppose that the fault signal $\fv(t)$ affects the output $\yv(t)$ of a system via the following dynamics:
\begin{equation*}\label{eq:general-fault-subsys-ss}
	\begin{aligned}
		\xv(t+1) &= \Am \xv(t)+\underbrace{\mx{\Bm^{(1)}_f &\Bm^{(2)}_f}}_{\eqqcolon\Bm_f} \underbrace{\mx{\fv_1(t) \\ \fv_2(t)}}_{\eqqcolon \fv(t)},\\
        \yv(t) &=\Cm \xv(t)+\underbrace{\mx{\Dm^{(1)}_f &\Dm^{(2)}_f}}_{\eqqcolon\Dm_f} \mx{\fv_1(t) \\ \fv_2(t)}\,,
	\end{aligned}
\end{equation*}
where $\fv_1(t)\in\Rbb^{n_{f_1}}$ and $\fv_2(t)\in\Rbb^{n_{f_2}}$ denote fault inputs and $\yv(t)\in\Rbb^\ny$ the output. The state-space realization $(\Am,\Bm_f,\Cm,\Dm_f)$ has order $n$ and is not necessarily minimal. In the following, the total fault subsystem and the fault subsystems associated with the pairs $(\Bm^{(1)}_f,\Dm^{(1)}_f)$ and $(\Bm^{(2)}_f,\Dm^{(2)}_f)$ are indicated by superscripts $f$, $f_1$ and $f_2$, respectively. Focusing on null-space-based diagnosis filters \cite{nyberg2006residual,ding2014data,sheikhi2025ddfi}, the residual signal is generated using the left null space of the extended observability matrix. Let $\exobsv^\mathrm{lker}$ be a basis for the left null space of $\exobsv$, i.e., $\ker\exobsv^\tran = \im(\exobsv^\mathrm{lker})^\tran$. Following the design in \cite{sheikhi2025ddfi}, the residual subspaces generated by $\fv_1(t)$ and $\fv_2(t)$ are given by $\rv_1(t)\in\im{\exobsv^\mathrm{lker}\toep^{f_1}}$ and $\rv_2(t)\in\im{\exobsv^\mathrm{lker}\toep^{f_2}}$, respectively. In \cite[Lemma~5]{sheikhi2025ddfi}, it is shown that the intersection of the residual subspaces is directly related to fault discernibility and its dimension can be characterized by
\begin{align*}
    &\dim{\left(\im{\exobsv^\mathrm{lker}\toep^{f_1}}\cap \im{\exobsv^\mathrm{lker}\toep^{f_2}}\right)} = \dim\ker\mx{\exobsv &\toep^f} \\
    &- \dim\ker\mx{\exobsv &\toep^{f_1}} - \dim\ker\mx{\exobsv &\toep^{f_2}}+\dim{\unobsv}\,.
\end{align*}

The intersection characterization in \cite[Theorem~2]{sheikhi2025ddfi} requires the minimality of every fault subsystem and, in the case of sensor faults, its observability with respect to each individual output. Unfortunately, the latter is not guaranteed by the former, making these assumptions rather restrictive in practical applications. In contrast to state-space minimality, left-invertibility is preserved by every subsystem obtained by removing a subset of fault inputs. Consequently, the generality of the statement in Theorem~\ref{thm:OT} allows the minimality assumption in \cite[Theorem~2]{sheikhi2025ddfi} to be relaxed, leading to
\begin{theorem}[Fault discernibility]\label{thm:OT-fault-leftinvertible}
    Let $(\Am,[\mxnb{\Bm^{(1)}_f &\Bm^{(2)}_f}],\Cm,[\mxnb{\Dm^{(1)}_f &\Dm^{(2)}_f}])$ be a left-invertible system and Assumption~\ref{asmp:sufficient-horizon-L} hold. Then,
    \begin{align*}
        \dim{\left(\im{\exobsv^\mathrm{lker}\toep^{f_1}}\cap \im{\exobsv^\mathrm{lker}\toep^{f_2}}\right)} = (\zeta^f_{\text{o}}+\zeta^f_\infty)-(\zeta^{f_1}_{\text{o}}+\zeta^{f_1}_\infty)-(\zeta^{f_2}_{\text{o}}+\zeta^{f_2}_\infty)\,.
    \end{align*}
\end{theorem}
Theorem~\ref{thm:OT-fault-leftinvertible} demonstrates that the dimension of intersection depends on the number of invariant zeros, including both transmission zeros and decoupling invariant zeros.

\subsection{Input reconstruction}
The input reconstruction problem is inherent in several problem classes, including inverse problems \cite{hansen2010discrete}, perfect tracking control \cite{zhang2025optimal}, fault estimation \cite{wan2016data}, and output matching \cite{markovsky2021behavioral}. In this section, we study the reconstruction error dynamics corresponding to the least-squares estimator and its connection to system zeros in linear cases using our results. Left-invertibility is a necessary condition for well-posedness; here, we provide an equivalent characterization of left-invertibility in Definition~\ref{dfn:system-invertibility}, which is particularly useful in data-driven settings: 
\begin{definition}[\cite{sain1969invertibility}]\label{dfn:left-invertibility-datadriven}
	Let $\tau\in\Zbb_{\geq 0}$. System $\Sigma$ is left-invertible with the delay $\tau$ if and only if $\rank{\toep[\tau+1]}-\rank{\toep[\tau]}=\nup$ (Note that $\rank{\toep[0]}=0$ by definition).
\end{definition}
Assume $\Sigma$ is left-invertible for some delay $\tau\geq\tau_0\in\Zbb_{> 0}$ where $\tau_0$ is the minimum delay for which $\Sigma$ is left-invertible. Then, for any $t\in\Zbb_{\geq 0}$, the data is generated according to
\begin{align*}
	\yv_{[t,t+L-1]} &= \exobsv\xv^\bstar(t) + \toep\uv^\bstar_{[t,t+L-1]}\\
    &= \toep[L,L-\tau]\uv^\bstar_{[t,t+L-\tau-1]} + \mx{\exobsv &\mxnb{\zero \\ \toep[\tau]}} \mx{\xv^\bstar(t)\\ \uv^\bstar_{[t+L-\tau,t+L-1]}}\,,
\end{align*}
where $\xv^\bstar(t), \uv^\bstar(t)$ are the true state an input trajectories, respectively.
By Definition~\ref{dfn:left-invertibility-datadriven}, the inherent delay $\tau_0$ guarantees that $\toep[\tau]$ is column-rank deficient, that is, it is impossible to uniquely reconstruct $\uv^\bstar_{[t+L-\tau,t+L-1]}$ even with known $\xv^\bstar(t)$, as discussed in \cite{kirtikar2011inputreconst}. However, in practice, $\xv^\bstar(t)$ is also unknown and, in particular, cannot be uniquely determined in data-driven applications either. Therefore, the goal is to obtain an unbiased reconstruction of $\uv^\bstar_{[t,t+L-\tau-1]}$ regardless of the value of $\xv^\bstar(t)$ and $\uv^\bstar_{[t+L-\tau,t+L-1]}$. Given only $\yv_{[t,t+L-1]}$, we define a linear estimator as $\hat{\uv}_{t,\tau,L}= \Thetam\yv_{[t,t+L-1]}$ with $\Thetam\in\Rbb^{(L-\tau)\nup\times L\ny}$. For an unbiased estimator, the parameter $\Thetam$ must satisfy the following conditions:
\begin{align*}\label{eq:input-reconst-unbiasedness-conditions}
		\text{(a) }\Thetam \mx{\exobsv &\mxnb{\zero \\ \toep[\tau]}} = \zero \,, \qquad\text{(b) }\Thetam \toep[L,L-\tau] = \ident\,.
\end{align*}

To make sure condition (a) is satisfied, the least-squares estimator should solve the following optimization:
\begin{align*}
	\min_{\uvbar\in\Us^{L-\tau}} \norm{\Qm(\yv_{[t,t+L-1]} -\toep[L,L-\tau]\uvbar)}\,,
\end{align*}
where $\im{\Qm^\tran} = \ker{\mx{\exobsv &\mxnb{\zero \\ \toep[\tau]}}^\tran}$. 
Then, the minimum norm solution leads to the following estimator
\begin{equation}\label{eq:input-estimator}
	\hat{\uv}_{t,\tau,L} = (\Qm \toep[L,L-\tau])^{+}\Qm\yv_{[t,t+L-1]}\,,
\end{equation}
where $(\cdot)^+$ denotes the Moore--Penrose pseudoinverse. For $\hat{\uv}_{t,\tau,L}$ to be unbiased estimator, condition (b) requires $\Qm \toep[L,L-\tau]$ has full column rank. In the sequel, by examining the reconstruction error, we show that $\Qm \toep[L,L-\tau]$ is column-rank deficient for systems with finite invariant zeros, resulting in a biased estimator. To this end, defining the reconstruction error $\ev_{t,\tau,L} \coloneqq \hat{\uv}_{t,\tau,L}-\uv^\bstar_{[t,t+L-\tau-1]}$ and pre-multiplying \eqref{eq:input-estimator} by $\Qm \toep[L,L-\tau]$ give
\begin{align*}
	\ev_{t,\tau,L} \in \ker{( \Qm \toep[L,L-\tau])} = \toep[L,L-\tau]^{-1} \ker{\Qm} =  \toep[L,L-\tau]^{-1} \im{\mx{\exobsv &\mxnb{\zero \\ \toep[\tau]}}}\,.
\end{align*}
Applying Theorem~\ref{thm:u0_OT} characterizes the error as an output-zeroing input direction for sufficiently large $\tau$ and $L$, as formalized in the following proposition:
\begin{proposition}\label{prop:input-reconst-error}
	Let $\Sigma$ be left-invertible and $L-\tau,\tau$ satisfy Assumption~\ref{asmp:sufficient-horizon-L}. Then, for any fixed $t\in\Zbb_{\geq 0}$ and any least-square estimator $\hat{\uv}_{t,\tau,L}$ in \eqref{eq:input-estimator}, the reconstruction error $\ev_{t,\tau,L}\in  \Us^\mathrm{fz}_{L-\tau}$.
\end{proposition}
We have now established $\ev_{t,\tau,L}\in\Us^\mathrm{fz}_{L-\tau}$ by Proposition~\ref{prop:input-reconst-error}, where $\Us^\mathrm{fz}_{L-\tau}$ is nonzero for systems with finite invariant zeros, implying that $\Qm \toep[L,L-\tau]$ is column-rank deficient. Following this, the dynamics of $\ev_{t,\tau,L}$ can also be characterized. Based on Theorem~\ref{thm:u0_OT}, $\Us^\mathrm{fz}_{L-\tau}$ is the subspace of all $(L-\tau)$-long trajectories of $\Us^\mathrm{fz}(\Sigma)$ with dimension $\zeta_{\text{o}}$. Moreover, from Lemma~\ref{lem:input-zero-autonomous}, there exist matrices $\Cm_{\zeta_{\text{o}}}, \Am_{\zeta_{\text{o}}}$ such that any trajectory of $\Us^\mathrm{fz}(\Sigma)$ admits a representation of the form $\Cm_{\zeta_{\text{o}}}\Am_{\zeta_{\text{o}}}^t\zv$ at time $t$, for some $\zv \in \Rbb^{\zeta_\text{o}}$. Putting altogether, we can conclude that $\ev_{t,\tau,L}^{[L-\tau-1]}= \Cm_{\zeta_\text{o}}\Am_{\zeta_\text{o}}^{L-\tau-1}\Am_{\zeta_\text{o}}^{t}\zv$ for a given $t$, where $\ev_{t,\tau,L}^{[j]}$ denotes its rows from $j\nup+1$ to $(j+1)\nup$. As a consequence, the error is governed by $\Am_{\zeta_\text{o}}$, whose eigenvalues are finite invariant zeros of $\Sigma$. Therefore, for every initial error $\ev_{t,\tau,L}^{[0]}$, if $\uv^\bstar$ is bounded, we have the following asymptotic unbiasedness condition
\begin{equation*}
	\lim_{L\to\infty} \ev_{t,\tau,L}^{[L-\tau-1]} = \zero \; \Longleftrightarrow \; \rho(\Am_{\zeta_\text{o}})<1\,.
\end{equation*}
This observation has also been pointed out in \cite{kirtikar2011inputreconst,wan2016data}; our statement is more general as it is expressed in terms of $\Am_{\zeta_\text{o}}$ and does not require the minimality assumption on $\Sigma$.

\subsection{Data-driven invariant zero computation}
Here we demonstrate the efficacy of Theorem \ref{thm:dd_zeros} in retrieving zeros from input--output data, and also illustrate how to adapt it to cases with measurement noise. For the latter, we evaluate the relative error of an estimated zero $z_{\text{est}}$ with respect to the true zero $z_{\text{true}}$ by $e = \norm{z_{\text{est}} - z_{\text{true}}}/\norm{z_{\text{true}}}.$

Consider the system $\Sigma$ with
\[ \mx{\Am & \Bm \\ \Cm & \Dm} = \left[
\begin{array}{cccccc|ccc} -7/8 & -7/4 & 0 & -7/4 & 0 & -7/4 & 53/24 & 0 & -53/24\\ 0 & 7/8 & 0 & 13/8 & 0 & 13/8 & -2 & 0 & 1\\ 27/16 & 27/16 & 13/16 & 27/16 & 0 & 27/16 & -77/24 & -1 & 77/24\\ 0 & 0 & 0 & -3/4 & 0 & -3/2 & 3 & 1 & -2\\ 1/8 & 1/8 & 1/8 & 1/8 & 15/16 & 1/8 & 0 & 0 & 0\\ 0 & 0 & 0 & 0 & 0 & 3/4 & -1 & -1 & 1\\\hline -2 & -1 & 2 & 2 & 1 & 0 & 4 & 0 & -4\\ 0 & 2 & 2 & 3 & 1 & 1 & 2 & 0 & -2\\ 2 & 2 & 2 & 2 & 1 & 0 & 0 & 0 & 0\\ 1 & 1 & 1 & 1 & 1 & 0 & 0 & 0 & 0
\end{array}
\right],\]
where $\nx = 6, \nup = 3, \ny = 4.$ The system is observable, left-invertible ($\dim\Rs^\bstar = 0$), but not controllable, with an input-decoupling invariant zero at $\q = 7/8$. Its other invariant zeros are a non-minimum phase transmission zero at $\q = 4/3$ and three zeros at infinity, $\zeta_\infty = 3,$ computed via $\dim\Ss^\bstar/\Rs^\bstar = \dim\Ss^\bstar = 3$ (see Theorem \ref{thm:zero_count_invariant_subspaces} and Fig.~\ref{fig:total-aling-diagram}). Since the number of finite invariant zeros is 2, we get $\dim\Vs^\bstar = 2.$ We computed $\mx{\exobsv[L] & \toep}$ for $L=1,...,\nx$ and confirmed that, for $L=5=\dim\Zs,$ $\dim\ker\mx{\exobsv[L] & \toep} = \dim\Ns^\bstar = 5, \dim\ker\toep = 3,$ and $\dim\preim{\exobsv[]}_L\im\toep = 2$, which corroborates Theorem~\ref{thm:OT}, Lemma~ \ref{lem:kerT}, and Proposition~\ref{prop:subspaces_toeplitz}, respectively.

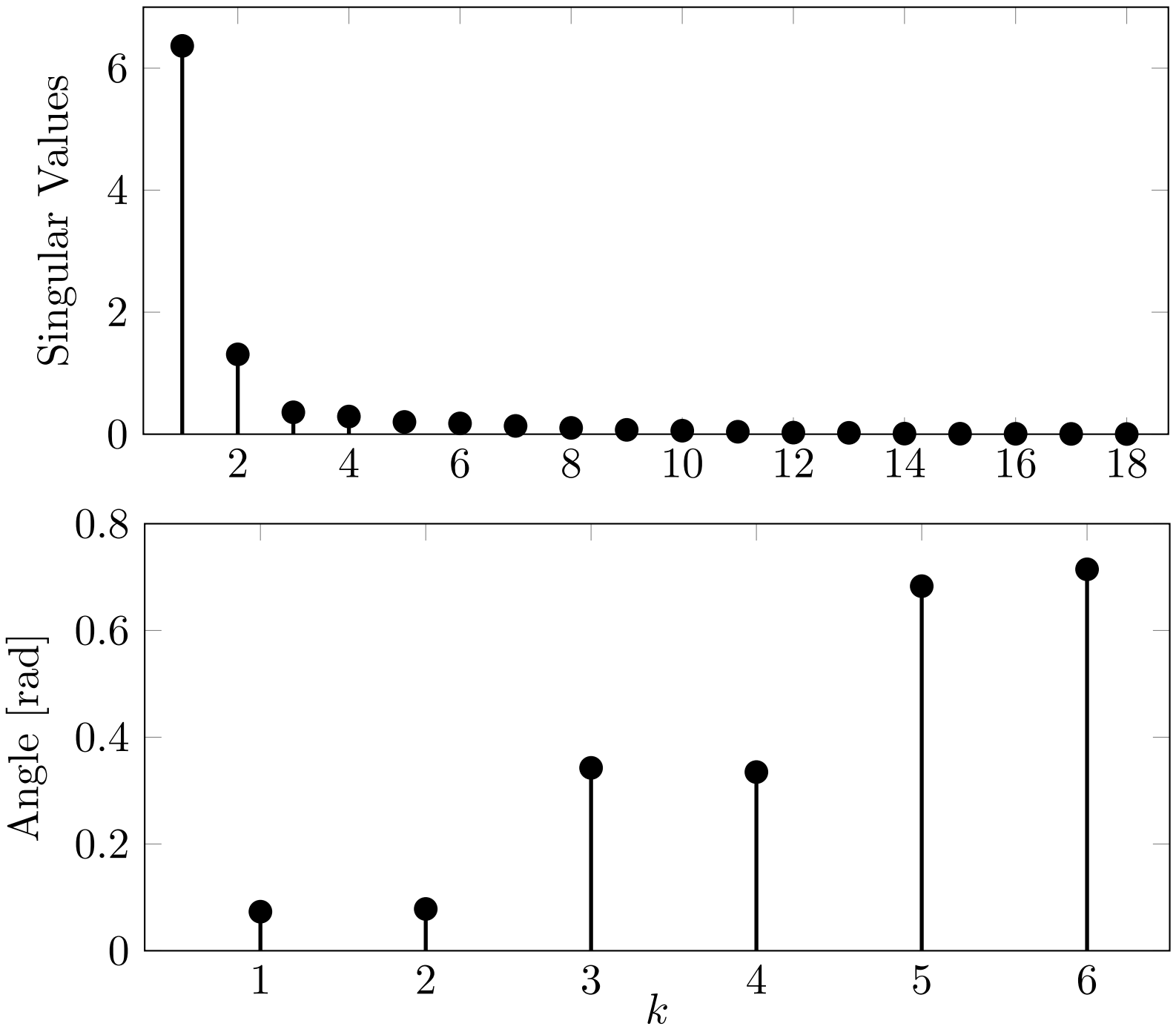
\begin{figure}[tp]
	\centering
%
\definecolor{mycolor1}{rgb}{0,0,0}%
\begin{tikzpicture}

\begin{axis}[%
width=0.6\linewidth,
height=0.25\linewidth,
scale only axis,
xmin=0.3,
xmax=18.75,
ymin=0,
ymax=7,
ylabel style={font=\color{mycolor1}, at={(axis description cs:0.05,0.5)}},
ylabel={Singular Values},
axis background/.style={fill=none}
]
\addplot[ycomb, color=black, line width=1pt, mark size=2.5pt, mark=*, mark options={solid, fill=black, black}] table[row sep=crcr] {%
1	6.36507363343289\\
2	1.30861609161083\\
3	0.358812605398589\\
4	0.289608050461165\\
5	0.200693395955853\\
6	0.176585012924343\\
7	0.135512889775737\\
8	0.103000627927916\\
9	0.0707674569496743\\
10	0.0570662891683828\\
11	0.0400838857585785\\
12	0.0256282044240242\\
13	0.0222590930232432\\
14	0.00911383000089261\\
15	0.00754014505521956\\
16	0.00647858750246584\\
17	0.00455781453944823\\
18	0.00270174281340286\\
};
\end{axis}

\end{tikzpicture}%
\par\hspace{-4mm}
%
\definecolor{mycolor1}{rgb}{0,0,0}%
\begin{tikzpicture}

\begin{axis}[%
width=0.6\linewidth,
height=0.25\linewidth,
scale only axis,
xmin=0.3,
xmax=6.5,
xlabel style={font=\color{mycolor1}},
xlabel={$k$},
xlabel style={yshift=8pt},
ymin=0,
ymax=0.8,
ylabel style={font=\color{mycolor1}, at={(axis description cs:0.02,0.5)}},
ylabel={Angle [rad]},
axis background/.style={fill=none}
]
\addplot[ycomb, color=black, line width=1pt, mark size=2.5pt, mark=*, mark options={solid, fill=black, black}, forget plot] table[row sep=crcr] {%
1	0.0731669632072121\\
2	0.0783065897914454\\
3	0.342624105190099\\
4	0.334756811419211\\
5	0.683044252054208\\
6	0.714604325738662\\
};
\end{axis}

\end{tikzpicture}%
    
	\caption{Top: Singular values of $\hat{\Um} = \hankel{U}{0,L+1,N}\hankel{Z}{0,L+M+1,N}^{\mathrm{ker}}$ in the numerical example. Bottom: Angle between the subspaces spanned by $\hat{\Um}^{(k)}_{[0:L]}$ and $\hat{\Um}^{(k)}_{[1:L+1]}$, for different guesses $k$ for the number of finite invariant zeros $\zeta$.}
	\label{fig:svs}
\end{figure}

We generated 100 data points with inputs comprised of a combination of sinusoids and pseudo-random numbers, and a random initial condition, and verified that the data is $2L$-informative. First, we applied Theorem \ref{thm:dd_zeros} to this noise-free data, indeed confirming that $\rank \hankel{U}{0,L+1,N}\hankel{Y}{0,2L+1,N}^{\mathrm{ker}} = 2 = \zeta$, and finding that the spectrum of $\Am_\zeta$ is 7/8 and 4/3, as expected.

To evaluate how noise affects the outlined approach, we added pseudo-random Gaussian white noise to the output with mean zero and variance 0.005, giving output signal-to-noise ratios between 50 and 71 dB. Denote by $\hankel{Z}{0,L+M+1,N}$ the block-Hankel matrix of the output corrupted by noise. Then, we set $L=5$ and followed Theorem \ref{thm:dd_zeros} to compute $\hat{\Um} \coloneqq \hankel{U}{0,L+1,N}\hankel{Z}{0,2L+1,N}^{\mathrm{ker}}$, which was full rank due to the noise. We used two criteria to deal with this. First, we inspected the singular values of $\hat{\Um}$ (Fig.~\ref{fig:svs}, top) to estimate its approximate rank. Second, denoting by $\hat{\Um}^{(k)}$ the top $k$ singular vectors of $\hat{\Um}$, we computed the angle between the subspaces spanned by $\hat{\Um}^{(k)}_{[0:L]}$ and $\hat{\Um}^{(k)}_{[1:L+1]}$ (Fig.~\ref{fig:svs}, bottom); in the noise-free case, Theorem \ref{thm:dd_zeros} gives that this angle should be zero. Based on the inspection of these two plots, it is apparent that $k=2=\zeta$ is a good estimate of the number of finite invariant zeros. Using $\hat{\Um}^{(2)}$ to compute $\Am_\zeta$, we obtained the spectrum  $\{0.8773, 1.3244\},$ giving relative errors of less than 0.7\%.

To establish a baseline to our approach, we also performed a two-step approach: subspace identification followed by invariant zero computation on the model. We applied N4SID \cite{van1994n4sid} on the noisy data using the correct state-space dimension\footnote{We used the Matlab routine \texttt{n4sid} with \texttt{Feedthrough} set to 1 and \texttt{DisturbanceModel} set to \texttt{none}. The latter setting corresponds to assuming white noise, as is the case of our numerical experiment.}. We ran 1000 simulations and used our proposed approach to retrieve the zeros using $\zeta=2$. On the same simulations, the two-step approach failed to retrieve zeros in all of them. For this reason, we conducted a line search over the tolerance of Matlab's invariant zero algorithm \texttt{tzero} until we got two zeros. Still, most zeros ended up very far from the true values, while our proposed approach retrieves zeros with relative errors below 10\% in almost all cases, see Table~\ref{tab:dd-zero-monte-carlo}. Importantly, the non-minimum-phase zero could rarely be identified via the two-step approach, which would leave, e.g., the system's vulnerability towards zero-dynamic attacks unnoticed.

\begin{table}[tb]
    \caption{Estimation error comparison between the direct approach provided in Theorem~\ref{thm:dd_zeros} and the two-step approach via N4SID~\cite{van1994n4sid}. The last column indicates the success rate.}
    \label{tab:dd-zero-monte-carlo}
    \vspace{5pt}
    \centering
    \begin{tabular}{lccc}
        \toprule
        Method & Mean & Std.~dev. & Relative error $\leq 10\%$ \\
        \midrule
        Proposed method &$0.026$ & $0.019$ & $99.6\%$ \\
        N4SID~\cite{van1994n4sid} + \texttt{tzero} &$0.493$ &$1.769$ &$3.8\%$ \\
        \bottomrule
    \end{tabular}
\end{table}

\subsection{Data-driven input redundancy detection}\label{ssec:dd input redundancy}
As a corollary of Proposition \ref{prop:uyperp dim}, we have $\nu = \rank{\hankel{U}{0,L+1,N}\hankel{Y}{0,L+1,N}^{\mathrm{ker}}}  - \rank{\hankel{U}{0,L,N}\hankel{Y}{0,L,N}^{\mathrm{ker}}}$ under Assumption~\ref{asmp:sufficient-horizon-L}. This fact can be used to detect input redundancy directly from input-output data.

\begin{figure}[t]
	\centering
%
\definecolor{mycolor1}{rgb}{0,0,0}%

\pgfplotsset{stem legend/.style={legend image code/.code={%
     \draw[#1] (-0.5cm,0cm) -- (0.08cm,0cm);
     \draw[#1] plot coordinates {(0.08cm,0cm)};
     \draw[opacity=0] (0.3cm,0cm); 
        }
    }
}

\begin{tikzpicture}

\begin{axis}[%
width=0.6\linewidth,
height=0.25\linewidth,
scale only axis,
xmin=0.3,
xmax=8.7,
ymin=0,
ymax=11,
ytick={0,2,4,6,8,10},
ylabel style={font=\color{mycolor1}, at={(axis description cs:0.05,0.5)}},
ylabel={Singular Values},
axis background/.style={fill=none},
legend style={legend cell align=left, align=left, fill=none, draw=none}
]
\addplot[ycomb, color=black, line width=1pt, mark size=2.5pt, mark=*, mark options={solid, fill=black, black}, stem legend] table[row sep=crcr] {%
1	9.48248501222529\\
2	8.56281350604568\\
3	7.88884255719769\\
4	6.19836477602975\\
5	0.407312708139184\\
6	0.288271415733281\\
};
\addlegendentry{$L$}

\addplot[ycomb, color=black, line width=1pt, mark size=2.5pt, mark=o, mark options={solid, draw=black}, stem legend] table[row sep=crcr] {%
1	9.82072855540487\\
2	9.43456494370871\\
3	8.07871107215581\\
4	7.0123361741083\\
5	6.25967393310792\\
6	0.416320501262746\\
7	0.337416199733614\\
8	0.255432599887219\\
};
\addlegendentry{$L+1$}

\end{axis}

\end{tikzpicture}%
	\caption{Singular values of $\hankel{U}{0,L+1,N}\hankel{Y}{0,L+1,N}^{\mathrm{ker}}$ and $\hankel{U}{0,L,N}\hankel{Y}{0,L,N}^{\mathrm{ker}}$ in the numerical example of Section \ref{ssec:dd input redundancy}.}
	\label{fig:svs_degenerate}
\end{figure}
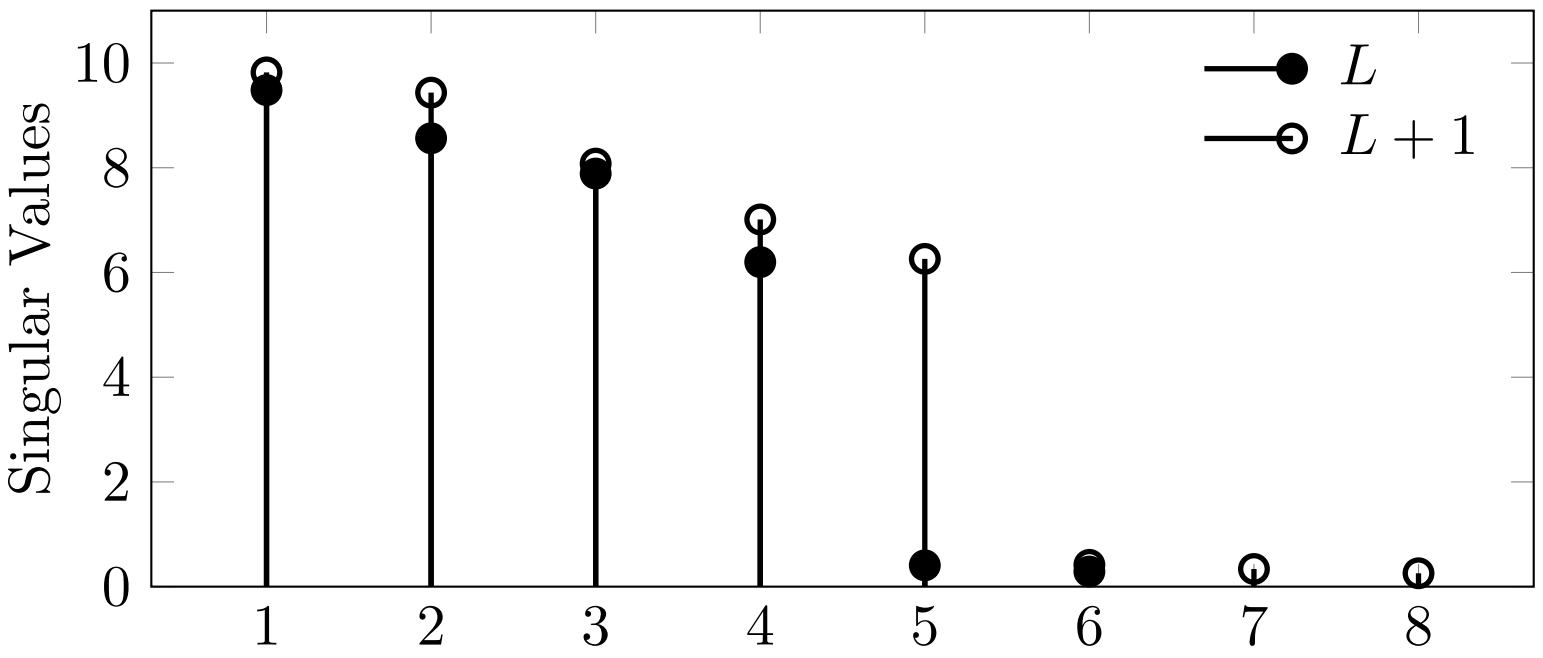

Consider the system $\Sigma$ extracted from \cite{gleizer2025output} with approximate values reported below\footnote{For the precise matrices, see the code at \url{https://gitlab.tudelft.nl/ggleizer/dd-zeros.git}.}
\[ \mx{\Am & \Bm \\ \Cm & \Dm} = \left[
\begin{array}{ccc|cc} 0 & 1 & 0 & 0 & 0.9378\\ 0 & 0 & 1 & 0 & 0.3278\\ -0.25 & 0.75 & 0.25 & 0 & 0.1146 \\\hline 
1 & 0 & 0 & -0.944 & 0\\ 0 & 1 & 0 & -0.33 & 0
\end{array}
\right],
\]
which is input-redundant with $\nu=1$. Like in the previous example, we generated 100 data points with inputs and random initial condition rendering the data $L$-informative with $L = 3$. Then we confirmed that $\rank{\hankel{U}{0,L+1,N}\hankel{Y}{0,L+1,N}^{\mathrm{ker}}}  - \rank{\hankel{U}{0,L,N}\hankel{Y}{0,L,N}^{\mathrm{ker}}} = 1$. Next, we added pseudo-random Gaussian white noise to the output with mean zero and variance 0.05, giving output signal-to-noise ratios between 21 and 28 dB. Inspecting the singular values of $\hankel{U}{0,L+1,N}\hankel{Y}{0,L+1,N}^{\mathrm{ker}}$ and $\hankel{U}{0,L,N}\hankel{Y}{0,L,N}^{\mathrm{ker}}$ (see Fig.~\ref{fig:svs_degenerate}) shows an abrupt increase from $L$ to $L+1$ at index 5, from nearly zero to about 6. Since this occurs at a single index, we can confirm that the degree of redundancy is 1.

Again, for the sake of comparison, we have identified the system using N4SID. The identified system $\widehat{\Sigma}$ was not detected as input redundant, but had a maximal number of transmission zeros ($\zeta = \nx = 3$). This is again expected, as the system is square, and small perturbations to the parameters in $\Am, \Bm, \Cm, \Dm$ should render the system with the same number of finite zeros as poles.

\section{Conclusion}\label{sec:conclusion}
This work provides a complete characterization of multivariable system zeros in data-driven settings by establishing a link to the output-zeroing problem. The results extend the existing theories to general non-minimal and degenerate systems with arbitrary numbers of inputs and outputs. In this regard, fundamental invariant subspaces from geometric control provide the theoretical basis connecting system zeros, structural properties, and the output-zeroing problem. Associated with these zeros are finite output-zeroing input sequences that maintain a zero output, with practical relevance to applications such as fault diagnosis and cybersecurity. Building on this characterization, we propose a direct data-driven approach to compute system zeros and corresponding output-zeroing input sequences, as opposed to the conventional two-step procedure of system identification followed by model-based computation. Importantly, the proposed method does not require the exact state-space dimension as an input.

\appendix

\section{Duality Between Subspaces}\label{apx:duality-between-subspaces} 

Here, we show the equivalence between \eqref{eq:inputcontaining-conditioned-invariant-subspace} and \eqref{eq:sstar_dual_vstar}. For this, the following fact is useful.
\begin{proposition}\label{prop:preimage_inclusion}
    For any two subspaces $\Vs, \Ws$ and any matrix $\Am$ with compatible dimensions, $\Ws \subseteq \preim{\Am}\Vs \iff \Am\Ws \subseteq \Vs.$
\end{proposition}
\begin{proof}
($\implies$) $\forall \wv \in \Ws,$ we have $\wv \in \{\vv \mid \Am\vv \in \Vs\} \implies \forall \wv \in \Ws, \Am\wv \in \Vs \implies \Am\Ws \subseteq \Vs.$

($\impliedby$) $\forall \wv \in \Ws,$ we have $\Am\wv \in \Vs \implies \forall \wv \in \Ws, \wv \in \preim{\Am}\Vs \implies \Ws \subseteq \preim{\Am}\Vs.$
\end{proof}

Now, using $\Vs \subseteq \Ws \iff \Vs^\perp \supseteq \Ws^\perp$,  and the formulas $(\Am^\tran\Vs)^\perp = \preim{\Am}\Vs^\perp$ and ${(\Vs \cap \Ws)^\perp} = \Vs^\perp + \Ws^\perp$, we get
\begin{align*}
    \Ss^\perp &\subseteq \preim{\big(\mx{\Am  &\Bm}^\tran\big)}\left((\Ss \times \Us)^\perp \cap (\ker{[\Cm \quad \Dm]})^\perp\right) \\
    &=\preim{\big(\mx{\Am  &\Bm}^\tran\big)}\left((\Ss^\perp \times \{\zero\}) + \im{\mx{\Cm^\tran \\ \Dm^\tran}}\right)\,.
\end{align*}
Using Proposition \ref{prop:preimage_inclusion} gives
\[ \mx{\Am^\tran \\ \Bm^\tran}\Ss^\perp \subseteq
(\Ss^\perp \times \{\zero\}) + \im{\mx{\Cm^\tran \\ \Dm^\tran}} = \mx{\ident_{\nx} \\ \zero}\Ss^\perp + \im{\mx{\Cm^\tran \\ \Dm^\tran}},\]
which is the same as \eqref{eq:sstar_dual_vstar}.

\section{Auxiliary Results}
The following results are used in the main developments.

\begin{proposition}\label{prop:preimage}
Let $\Am \in \Rbb^{n\times m}$ be a matrix and $\Vs \subseteq \Rbb^{n}$ be a linear subspace. Then
\begin{equation}\label{eq:preimage_dim}
    \dim(\preim{\Am}\Vs) = \dim\ker\Am + \dim(\im\Am\cap\Vs).
\end{equation} 
\end{proposition}
\begin{proof}
    Let $T: \preim{\Am}\Vs \to \Rbb^n$ be the restriction of $\xv \to \Am\xv$ to the domain $\preim{\Am}\Vs$. The kernel of $T$ is $\{\xv \mid \Am\xv = 0, \Am\xv \in \Vs\} = \ker\Am$ and the image is $\{\Am\xv \mid \xv \in \Am^{-1}\Vs\} = \{\Am\xv \mid \Am\xv \in \Vs\} = \im\Am \cap \Vs.$ The result then arrives from the rank-nullity theorem.
\end{proof}

\begin{proposition}\label{prop:ker[A B]}
    $\dim\ker\mx{\Am & \Bm} = \dim\ker\Bm + \dim(\preim{\Am}\im\Bm) = \dim\ker\Am + \dim(\preim{\Bm}\im\Am)$.
\end{proposition}
\begin{proof}
    It follows from \cite[Fact~3.14.15]{bernstein2018scalar} and Proposition~\ref{prop:preimage}.
\end{proof}

\begin{lemma}\label{lem:A+B and preimage}
Let $\Zm$ be a basis for $\ker(\Am\Xm + \Bm\Ym)$, where $\mx{\Xm^\tran & \Ym^\tran}^\tran$ is right-invertible. Then, $\im\Ym\Zm = \preim{\Bm}\im\Am.$    
\end{lemma}
\begin{proof}
    Let $\mx{\Um^\tran & \Vm^\tran}^\tran$ be a basis for $\ker{\mx{\Am & \Bm}}$. Then, $\im\Vm = \Bm^{-1}\im\Am.$ Hence,
    \begin{align*}
        \im\Vm &= \mx{\zero & \ident}\ker\mx{\Am & \Bm} 
        = \mx{\zero & \ident}\mx{\Xm \\ \Ym}\ker\left(\mx{\Am & \Bm}\mx{\Xm \\ \Ym}\right) \\&
        = \Ym\ker(\Am\Xm + \Bm\Ym) = \Ym\im\Zm\,,
    \end{align*}
    where the second equality follows from \cite[Fact 3.13.3]{bernstein2018scalar}.
\end{proof}

\section{Technical Proofs}\label{apx:proofs}
This section contains detailed proofs in order of appearance.

\subsection{Proof of Theorem~\ref{thm:zero_count_invariant_subspaces}}\label{prf:zero_count_invariant_subspaces}
Item (a) comes from \cite[Theorem~4]{aling1984nine}, which gives that the number of zeros at infinity is $\dim(\Vs^\bstar + \Ss^\bstar) - \dim(\Vs^\bstar),$ and using the fact that $(\Vs^\bstar + \Ss^\bstar)/\Vs^\bstar =  \Ss^\bstar/\Rs^\bstar$. Fix any friend $\Fm \in \mathscr{F}(\Vs^\bstar)$. We have that $\sigma({\Am+\Bm\Fm}|_{\Vs^{\bstar}/\Rs^{\bstar}})$ are the invariant zeros of the system \cite[Theorem~2(f)]{aling1984nine}, implying (b). 
The number of output-decoupling system zeros that are not invariant is $\dim(\Rs^\bstar \cap \unobsv)$, by removing the transmission zeros from total system zeros \cite[Theorem~2(e)]{aling1984nine} and then intersecting with the output-decoupling zeros \cite[Theorem~2(c)]{aling1984nine}. The sum of kernel indices in \cite[Theorem~6]{aling1984nine} results in $\dim(\Rs^\bstar / \unobsv)$. Therefore, the sum of kernel indices and output-decoupling system zeros that are not invariant is $\dim(\Rs^\bstar)$.
Finally, adding (a) and (b) gives the total number of output-nulling zeros, which is $\dim(\Vs^{\bstar}/\Rs^{\bstar}) + \dim(\Ss^\bstar/\Rs^\bstar) + \dim(\Rs^\bstar) = \dim(\Vs^{\bstar}) + \dim(\Ss^\bstar/\Rs^\bstar) = \dim\Ns^\bstar$.

\subsection{Proof of Lemma~\ref{lem:sufficient-L-for-observability-reachability}}\label{prf:sufficient-L-for-observability-reachability}
We begin by proving the equality for the observability matrix. To this end, it suffices to show $\ker{\exobsv} = \ker{\exobsv[\nx]}$ due to the rank-nullity theorem. Since the equality holds for any $L\geq\nx$ by the Cayley--Hamilton theorem, we only consider the case $\dim{\Zs}+1\leq L < \nx$ without loss of generality.

($\ker{\exobsv} \supseteq \ker{\exobsv[\nx]}$) Since $\ker{\exobsv[\nx]} = \ker{\exobsv} \cap \big(\bigcap^{\nx-1}_{i=L}\ker{(\Cm\Am^i)}\big)$, 
the desired inclusion follows by construction.

($\ker{\exobsv} \subseteq \ker{\exobsv[\nx]}$)
Note that $\ker{\Cm}\subseteq \Zs$ by definition, leading to $\dim{\ker{\Cm}}\leq \dim{\Zs}$. Moreover, rewriting the observability matrix as $\ker{\exobsv} = \bigcap^{L-1}_{i=0}\ker{(\Cm\Am^i)}$, we obtain \linebreak$\ker{\exobsv}\subseteq \ker{\Cm}\subseteq \Zs$. To establish the desired inclusion, define $\unobsv_i \coloneqq \unobsv_{i-1}\cap\ker{(\Cm\Am^i)}$ with $\unobsv_{0}=\ker{\Cm}$ for $i\geq 1$. We split the proof into two main parts: the fixed-point convergence of the sequence $\{\unobsv_i\}_{i\geq 0}$ and the sufficiency of the condition $i\geq \dim{\Zs}$ for this convergence.  

\textbf{Convergence}: We prove that, given $i\geq 0$, the condition $\unobsv_i = \unobsv_{i+1}$ implies $\unobsv_i = \unobsv_{i+j}$ for all $j\geq 1$. To achieve this, expressing $\unobsv_i$ alternatively as $\unobsv_{i} = \unobsv_0 \cap \preim{\Am}\unobsv_{i-1}$ simplifies the proof. To see this, consider $\unobsv_1 = \ker{\Cm} \cap \ker(\Cm\Am) = \unobsv_0 \cap \preim{\Am}\unobsv_0$ using the property $\ker(\Cm\Am) = \Am^{-1}\ker{\Cm}$, and
\begin{align*}
    \unobsv_2 
= \ker{\Cm} \cap \ker(\Cm\Am) \cap \ker(\Cm\Am^2)
=\unobsv_0 \cap \Am^{-1}\big(\ker\Cm \cap \ker(\Cm\Am)\big)=\unobsv_0 \cap \Am^{-1}\unobsv_1\,,
\end{align*}
where the general expression follows by induction. As a result, if $\unobsv_i = \unobsv_{i+1}$, then $\unobsv_{i+2} = \unobsv_0 \cap \preim{\Am}\unobsv_{i+1} = \unobsv_0 \cap \preim{\Am}\unobsv_{i} = \unobsv_{i+1}$. Thus, by induction, $\unobsv_i = \unobsv_{i+j}$ holds for all $j\geq 1$. 

\textbf{Sufficiency}: We show $\unobsv_i = \unobsv_{i+1}$ for $i\geq \dim{\Zs}$ (equivalently, $L\geq \dim{\Zs}+1$), where $i = L-1$. The inclusion $\unobsv_i \supseteq \unobsv_{i+1}$ holds by definition, which leads to showing only $\unobsv_i \subseteq \unobsv_{i+1}$ when $i\geq \dim{\Zs}$. Since $\ker{\exobsv}\subseteq\Zs$, we have $\unobsv_i\subseteq \Zs$ from the identity $\unobsv_i = \ker{\exobsv[i+1]}$. Thus, $\dim{\unobsv_i}\leq \dim{\Zs}$. Furthermore, by construction, the sequence $\{\unobsv_i\}_{i\geq 0}$ is monotonically non-increasing, therefore $\dim{\unobsv_i}$ decreases by at least one or remains the same at each step, i.e., $\dim{\unobsv_{i+1}} \leq \dim{\unobsv_{i}}$. Suppose $\unobsv_j \neq \unobsv_{j+1}$ for $j=0,\dots, i-1$ with $\unobsv_0=\ker{\Cm}$. Then, the monotonicity and $\dim{\unobsv_0}\leq \dim{\Zs}$ imply $\dim{\unobsv_i}\leq 0$ since $i\geq \dim{\Zs}$; hence $\unobsv_i=\{\zero\}\subseteq \unobsv_{i+1}$. On the other hand, if $\unobsv_j = \unobsv_{j+1}$ at any step $j<i$, the inclusion $\unobsv_i \subseteq \unobsv_{i+1}$ follows immediately from the convergence argument.

The equality for the reachability matrix can be proved by applying the preceding argument to the dual system $\Sigma^\tran$ and using the invariance of matrix rank under transposition and permutation; finishing the proof.

\subsection{Proof of Lemma~\ref{lem:OT-Vstar}}\label{prf:OT-Vstar}
($\implies$) The proof of this direction is similar to that in \cite[Lemma~III.3]{sanjeevini2020countingzeros}. Let $\xv(0)=\xvbar\in\Vs^\bstar$. By definition of $\Vs^\bstar$, there exists $\uv(0)$ such that
\begin{equation*}
    \begin{aligned}
    \xv(1) &= \Am \xvbar+\Bm \uv(0)\,, \\
    \zero &=\Cm \xvbar+\Dm \uv(0)\,,
\end{aligned}
\end{equation*}
in which $\xv(1)\in\Vs^\bstar$ follows from \eqref{eq:outputnulling-controlled-invariant-subspace}. By iterating the system dynamics for $L-1$ additional steps, the state sequence $\{\xv(t)\}_{t=0}^{L-1}$ remains in $\Vs^\bstar$ due to the invariance property. Consequently, the corresponding input sequence $\{\uv(t)\}_{t=0}^{L-1}$ defines the vector $\uvbar=\uv_{[0,L-1]}$. It then follows from Proposition~\ref{prop:null-OT-outputzeroing} that $(\xvbar, \uvbar) \in \ker \mx{\exobsv & \toep}$.

($\impliedby$) Assume, for the sake of contradiction, that $\xv(0)=\xvbar \not\in \Vs^\bstar$, and $\uv_{[0,L-1]}=\uvbar$. Since $(\xvbar, \uvbar) \in \ker \mx{\exobsv & \toep}$ and $L\geq\dim\Zs+1$, it follows that $\yv(t) = \zero$ for all $t = 0, 1, \dots,\dim{\Zs}, \dots, L-1$. Consequently, $\xvbar \in \Vs_{\dim{\Zs}}$, which equals $\Vs^\bstar$ by Lemma \ref{lem:finite-time-invariance}. This contradicts the assumption that $\xvbar \not\in \Vs^\bstar$, and hence $\xvbar\in\Vs^\bstar$.

\subsection{Proof of Lemma~\ref{lem:dimOT-dimT-and-dimVstar}}\label{prf:dimOT-dimT-and-dimVstar}
Let $\pi_x:\ker{\mx{\exobsv &\toep}}\rightarrow \Xs$ be the coordinate projection onto the first component restricted to $\ker{\mx{\exobsv &\toep}}$, defined by $\pi_x(\xvbar,\uvbar)=\xvbar$. By Lemma~\ref{lem:OT-Vstar}, it is immediate that $\im{\pi_x}=\Vs^\bstar$. Therefore, $\dim{(\im{\pi_x})}=\rank{\pi_x}=\dim{\Vs^\bstar}$. In addition, the associated null space to the linear map $\pi_x$ is defined as $\ker{\pi_x}\coloneqq\{(\xvbar,\uvbar)\in \ker{\mx{\exobsv &\toep}\mid \pi_x(\xvbar,\uvbar)=\zero}\}$. Since $(\xvbar,\uvbar)\in \ker{\pi_x}$ if and only if $\uvbar\in\ker{\toep}$ (by definition), $\dim{(\ker{\pi_x})}=\dim{(\ker{\toep})}$. From the rank-nullity theorem, we have $\dim{(\ker{\mx{\exobsv &\toep}})}=\rank{\pi_x}+\dim{\ker{\pi_x}}=\dim{\Vs^\bstar}+\dim{(\ker{\toep})}$. This concludes the proof.

\subsection{Proof of Proposition~\ref{prop:subspaces_toeplitz}}\label{prf:subspaces_toeplitz}
The expression \eqref{eq:vstar_toep} is a direct consequence of Lemma~\ref{lem:OT-Vstar}. To prove \eqref{eq:sstar_toep}, substituting \eqref{eq:vstar_toep} into the dual expression of $\Ss^\bstar$ in Remark~\ref{rmk:dualexpression-Sstar} gives
\[ \Ss^\bstar = \Big(\preim{\big(\mx{\Bm & \Am\Bm & \cdots}^\tran\big)}\im\toeptilde\Big)^\perp,\]
where $\toeptilde$ is as in Lemma \ref{lem:transpose-toep}, and $L>\dim\Zs(\Sigma^\tran)$ according to Lemma~\ref{lem:finite-time-invariance}. Setting $M=L>\dim\Zs(\Sigma^\tran)$ and applying the formula $(\Am^\tran\Vs)^\perp = \preim{\Am}\Vs^\perp$ then lead to
\[ \Ss^\bstar = \mx{\Bm & \Am\Bm& \cdots}\ker\toeptilde[M]^\tran.\]
From Lemma \ref{lem:transpose-toep}, we have that $\toeptilde[M]^\tran = \Pm_2\toep\Pm_1 \implies \ker(\toeptilde[M]^\tran) = \ker(\Pm_2\toep[M]\Pm_1) = \ker(\toep[M]\Pm_1)$ (by invertibility of $\Pm_2$). Now, using $\Pm_1^{-1} = \Pm_1,$
\begin{align*}
    \ker(\toep[M]\Pm_1) = \{\xv \mid \toep[M]\Pm_1\xv = \zero\} &= \{\Pm_1^{-1}\zv \mid \toep[M]\zv = \zero\} 
    = \Pm_1\ker\toep[M],
\end{align*}
which leads to $\Ss^\bstar = \mx{\Bm & \Am\Bm& \cdots}\Pm_1\ker\toep[M] = \mx{\cdots & \Am\Bm & \Bm}\ker\toep[M] = \exctrb[M]\ker\toep[M]$.

\subsection{Proof of Lemma~\ref{lem:kerT}}\label{prf:kerT}
In order to prove Lemma~\ref{lem:kerT}, the following lemmas are necessary:
\begin{lemma}\label{lem:toepL+M}
    For any $L,M \in\Zbb_{\geq 0}$ satisfying the condition in Assumption~\ref{asmp:sufficient-horizon-L}, \[\dim\ker\toep[L+M]=\dim\ker\toep[L]+\dim\ker\toep[M]-\zeta_\infty.\]
\end{lemma}
\begin{proof}
    See Appendix~\ref{prf:toepL+M}.
\end{proof}

\begin{lemma}\label{lem:deltatoep}
    For any $L > \dim\Zs$, $\dim\ker\toep[L+1] - \dim\ker\toep = \nu$.
\end{lemma}
\begin{proof}
    See Appendix~\ref{prf:deltatoep}.
\end{proof}
\noindent\textbf{Proof of the main claim.} For any positive integer $M\geq L$, Lemma~\ref{lem:deltatoep} yields $\dim\ker\toep[M+1] - \dim\ker\toep[M] = \nu$.
Applying this recursively $L$ times gives
\[ \dim\ker\toep[M+L] - \dim\ker\toep[M] = L\nu. \]
Now, from Lemma~\ref{lem:toepL+M}, we get
\[
         \dim\ker\toep[L+M] - \dim\ker\toep[M] = \dim\ker\toep[L] -\zeta_\infty.
\]
 Subtracting these last two equations gives
 \[
    0 = \dim\ker\toep[L] - L\nu - \zeta_\infty,
 \]
 which is equivalent to the desired expression. 

 The left-invertible case (which is proven in \cite{sanjeevini2022zerodynamics}) is a consequence of Proposition~\ref{prop:invertibility}(iv)(a), which gives $\dim(\Vs^\bstar \cap \Bm \ker \Dm) = 0.$

 For the right-invertible case, observe that $\dim{\ker{\toep}} + \rank{\toep} = L\nup$. Moreover, since the rank is invariant under transposition, $\rank{\toep} = \rank{\toep^\tran} = L\ny - \dim{\ker{\toep^\tran}}$. Denote by $\toeptilde$ the block Toeplitz matrix corresponding to the transposed transfer function matrix $\Gm^\tran(\q)$. Then $\toeptilde$ satisfies the structural condition of \cite[Theorem~IV.8]{sanjeevini2020countingzeros}, giving $\dim{\ker{\toeptilde}}=\zeta_\infty(\Gm^\tran(\q))$. Furthermore, the number of infinite zeros is invariant with respect to the transposed system.
 Applying Lemma \ref{lem:transpose-toep}, we get $\dim{\ker{\toep^\tran}} = \dim{\ker{\toeptilde}} = \zeta_\infty$. Hence, if $\nup > \ny$, $\dim{\ker{\toep}} = L\nup - (L\ny - \zeta_\infty)$, proving the result.

\subsubsection{Proof of Lemma~\ref{lem:toepL+M}}\label{prf:toepL+M}
Fix $L,M$ according to Assumption~\ref{asmp:sufficient-horizon-L}. From
\[ \toep[L+M] = \mx{\toep[L] & \zero \\ \exobsv[M]\exctrb & \toep[M]},\]
we use Proposition~\ref{prop:ker[A B]} to get
\begin{align*} \dim\ker\toep[L+M] &= \dim\ker\mx{\zero \\ \toep[M]} + \dim \preim{\mx{\toep[L] \\ \exobsv[M]\exctrb}}\im\mx{\zero \\ \toep[M]} \\&= \dim\ker\toep[M] + \dim\preim{\mx{\toep[L] \\ \exobsv[M]\exctrb}}\im\mx{\zero \\ \toep[M]}
\eqqcolon \dim\ker\toep[M] + \dim\mathcal{U}_L,
\end{align*}
giving the formula
\begin{equation}\label{eq:fNM_recurrence}
    \dim\ker\toep[L+M]=\dim \mathcal{U}_L+\dim\ker\toep[M].
\end{equation}
By definition, the subspace $\mathcal{U}_L$ is that set of all $\uv$ for which there exists a vector $\vv$ giving
\[
\toep[L]\uv=0,
\qquad
\toep[M]\vv=-\exobsv[M]\exctrb\uv.
\]
By Proposition~\ref{prop:subspaces_toeplitz}, we have that $\Vs^\bstar=\preim{\exobsv[]}_M\im \toep[M]$. Therefore, the second equation is equivalent to
\(
\exctrb[L]\uv\in \Vs^\bstar.
\)
At the same time, $\uv\in\ker \toep[L]$, giving, by Proposition~\ref{prop:subspaces_toeplitz}, that $\exctrb[L]\uv\in \Ss^\bstar$. As such, we have that
\(
\exctrb[L]\uv\in \Vs^\bstar \cap \Ss^\bstar = \Rs^\bstar,
\)
which gives that $\mathcal{U}_L=\{\uv\in\ker\toep[L] \mid \exctrb[L]\uv\in \Rs^\bstar\}$.

To determine the dimension of $\mathcal{U}_L$, consider the map
\[
\phi:\ker \toep[L]\to \Ss^\bstar,
\qquad
\phi(\uv)=\exctrb[L]\uv,
\]
and its restriction to $\mathcal{U}_L$, $\phi|_{\mathcal{U}_L}.$ Both maps are surjective, and their kernels satisfy (see \cite[p.~63]{roman2005advanced})
\begin{align*}
    \ker\phi &= \ker \toep[L] \cap \ker \exctrb[L] = \ker \toep[L] \cap \preim{\exctrb[]}_L\{\zero\} = \ker \toep[L] \cap \preim{\exctrb[]}_L\{\zero\} \cap \preim{\exctrb[]}_L\Rs^\bstar = \ker\phi|_{\mathcal{U}_L}.
\end{align*}
Applying the rank-nullity theorem on both $\phi$ and $\phi|_{\mathcal{U}_L}$ gives
\begin{align*}
    \dim\ker\toep[L] &= \dim\ker\phi + \dim\Ss^\bstar, \\
    \dim\mathcal{U}_L &= \dim\ker\phi + \dim\Rs^\bstar.
\end{align*}
Subtracting, we get that
\begin{align*}
    \dim\mathcal{U}_L &= \dim\ker\toep[L] -(\dim\Ss^\bstar - \dim\Rs^\bstar)\\
    &= \dim\ker\toep[L] -(\dim\Ss^\bstar/\Rs^\bstar) = \dim\ker\toep[L] - \zeta_\infty,
\end{align*}
where in the last step, we used Theorem \ref{thm:zero_count_invariant_subspaces}. Substituting in \eqref{eq:fNM_recurrence}, we achieve the desired result.

\subsubsection{Proof of Lemma~\ref{lem:deltatoep}}\label{prf:deltatoep}
We use again Proposition~\ref{prop:ker[A B]} on $\toep[L+1] = \mx{\Dm & \zero \\ \exobsv[L]\Bm & \toep}$ to get
\begin{equation}\label{eq:delta_toep_lemma}
\begin{aligned} \dim\ker\toep[L+1] &= \dim\ker\mx{\zero \\ \toep} + \dim\preim{\mx{\Dm \\ \exobsv[L]\Bm}}\im\mx{\zero \\ \toep[L]} \\ &= \dim\ker\toep + \dim\preim{\mx{\Dm \\ \exobsv[L]\Bm}}\im\mx{\zero \\ \toep[L]} \eqqcolon \dim\ker\toep[L] + \dim\mathcal{W}.
\end{aligned}
\end{equation}
With similar arguments as in Lemma \ref{lem:toepL+M}, we get that \(\mathcal{W} = \preim{\Bm}\Vs^\bstar \cap \ker\Dm.\) By Definition \ref{dfn:inputredundancy}, $\dim\mathcal{W} = \nu$. Thus, replacing in \eqref{eq:delta_toep_lemma} gives the desired result.

\subsection{Proof of Theorem~\ref{thm:OT}}\label{prf:OT}
Applying Lemma \ref{lem:dimOT-dimT-and-dimVstar} and Lemma~\ref{lem:kerT}, we obtain
\[\dim\ker\mx{\exobsv & \toep} = \dim\Vs^\bstar + 
\zeta_\infty + L\nu.\]
From Theorem \ref{thm:zero_count_invariant_subspaces}, we see that $\dim\Vs^\bstar + 
\zeta_\infty = \dim\Vs^\bstar + \dim\Ss^\bstar/\Rs^\bstar = \Ns^\bstar,$ which provides the main result. The right-invertible case in Lemma~\ref{lem:kerT} gives $\nu = \nup-\ny$, providing the respective expression in this theorem.

Finally, the expression for the left-invertible case follows likewise from Lemma \ref{lem:dimOT-dimT-and-dimVstar} and Lemma~\ref{lem:kerT}, and using the fact that $\Rs^\bstar = \{\zero\},$ so that $\dim\Vs^\bstar = \dim\Vs^\bstar/\Rs^\bstar = \zeta$ (Theorem~\ref{thm:zero_count_invariant_subspaces}).

\subsection{Proof of Proposition~\ref{prop:uyperp dim}}\label{prf:uyperp dim}
A basis for the null space of $\hankel{Y}{0,L,N}$ is also a basis for the null space of the right-hand side of the data equation \eqref{eq:data-equation-hankel}. 
Therefore, using $L$-informativity and applying Lemma \ref{lem:A+B and preimage} gives
\[ \im(\hankel{U}{0,L,N}\hankel{Y}{0,L,N}^{\mathrm{ker}}) 
=
\preim{\toep[]}_L\im{\exobsv[L]}.
\]
Applying Proposition~\ref{prop:ker[A B]}, we achieve
\begin{align*}
    \dim\preim{\toep[]}_L\im{\exobsv[L]} &= \dim\ker\mx{\exobsv & \toep}-\dim\unobsv = \dim(\Ns^\bstar/\unobsv) + L\nu,
\end{align*}
where the last equality follows from Theorem \ref{thm:OT}, the inclusion $\unobsv\subseteq\Vs^\bstar$ established in Corollary~\ref{corol:kerO-subset-Vstar}, and the fact that $\Vs^\bstar\subseteq\Ns^\bstar$.

\subsection{Proof of Theorem~\ref{thm:u0_OT}}\label{prf:u0_OT}
By time-invariance, we can constrain the analysis by setting $t=0$. Fix a trajectory, call $\uv_{\text{p}} \coloneqq \uv^{\mathrm{fz}}_{[0,L-1]}$ and $\uv_{\text{f}} \coloneqq \uv^{\mathrm{fz}}_{[L,L+M-1]}$. By Definition~\ref{def:fzero_input}, there exists an initial state $\xv(0)$ such that $\yv(t) = 0$ for all $t\geq0$. Fix any such $\xv(0)\eqqcolon\xv_0$. Since $\xv(L) = \Am^L\xv_0 + \exctrb\uv_{\text{p}}$, zero output for $t \geq 0$ gives
\begin{subequations}\label{eq:u0_split}
\begin{align}
    \exobsv\xv_0 + \toep\uv_{\text{p}} &= \zero, \label{eq:u0_past} \\
    \exobsv[M]\Am^L\xv_0 + \exobsv[M]\exctrb\uv_{\text{p}} + \toep[M]\uv_{\text{f}} &= \zero. \label{eq:u0_future}
    \end{align}
\end{subequations}
Combining these two equations gives
\[ -\toep[L+M,L]\uv_{\text{p}} = \exobsv[L+M]\xv_0 + \begin{bmatrix}\zero \\ \toep[M]\end{bmatrix}\uv_{\text{f}},\]
which implies 
\[ \toep[L+M,L]\uv_{\text{p}} \in\im\begin{bmatrix} \exobsv[L+M] & \begin{matrix}\zero \\ \toep[M]\end{matrix}\end{bmatrix} \implies \uv_{\text{p}} \in \Us^\mathrm{fz}_L.\]
This concludes the proof of necessity for \eqref{eq:u0}.

To show that $\Us^\mathrm{fz}_L$ is the set of all $L$-long subsequences of $\Us^\mathrm{fz}(\Sigma),$ choose $\uv_{\text{p}} \in \Us^\mathrm{fz}_L$. By time invariance, it suffices to show that there exist $\xv(0), \{\uv(t)\}_{t\geq 0}$  such that $\{\uv(t)\}_{t=0}^{L-1} = \uv_p$ leads to $\yv(t) = \zero$ for all $t \in \Zbb_{\geq 0}$. 

Since $\uv_{\text{p}} \in \Us^\mathrm{fz}_L$, there exist $\xv_0\in\Vs^\bstar, \uv_{\text{f}}\in \Us^{M}$ satisfying \eqref{eq:u0_split}. Therefore, setting $\xv(0) = \xv_0$ and $\{\uv(t)\}_{t=0}^{L-1} = \uv_{\text{p}}$, which satisfy \eqref{eq:u0_future}, gives $\exobsv[M]\xv(L)+\toep[M]\uv_{\text{f}}=\zero$, implying $\xv(L)\in\Vs^\bstar$ and $\yv(t) = \zero, t = 0,1,...,L-1$ by $M$ satisfying Assumption~\ref{asmp:sufficient-horizon-L} and Lemma~\ref{lem:OT-Vstar}. By controlled-invariance of $\Vs^\bstar,$ there exists $\{\uv(t)\}_{t\geq L}$ such that $\yv(t) = \zero$ for all $t \geq L$. This concludes the proof of \eqref{eq:u0}.

\def\OOT{\begin{bmatrix} \exobsv[L+M] & \begin{matrix}\zero \\ \toep[M]\end{matrix}\end{bmatrix}}
\def\OTLk{\begin{bmatrix} \exobsv[L+M] & \toep[L+M]\end{bmatrix}}

To compute the dimension $\dim\Us^\mathrm{fz}_L$, we start by computing
\begin{align*} & \dim{\im{\OTLk}}
= \dim \left(\im \toep[L+M,L] + \im \OOT\right)\\
& \qquad = \dim \im \toep[L+M,L] + \dim \im \OOT - \dim\left(\im \toep[L+M,L] \cap \im \OOT\right) \\
& \qquad \overset{\text{(i)}}{=} L\nup - \dim\ker \toep[L+M,L] + \dim \im \OOT - \dim\left(\im \toep[L+M,L] \cap \im \OOT\right)\\
& \qquad \overset{\text{(ii)}}{=} L\nup - \dim \preim{\toep[]}_{L+M,L} \OOT + \dim \im \OOT \\
& \qquad = L\nup - \dim\Us^\mathrm{fz}_L + \dim \im \OOT\,,
\end{align*}
where equality (i) holds by the rank-nullity theorem, and equality (ii) follows from Proposition~\ref{prop:preimage}. Applying the rank nullity theorem on Theorem \ref{thm:OT}, we get \[\dim{\im{\OTLk}} = \nx + (L+M)\nup - \dim\Vs^\bstar - \zeta_\infty - (L+M)\nu.\] Therefore,
\begin{align}
    \dim\Us^\mathrm{fz}_L &= \dim\Vs^\bstar + \zeta_\infty + (L+M)\nu + \dim \im \OOT - (\nx + M\nup) \notag\\
    &= \dim\Vs^\bstar + \zeta_\infty + (L+M)\nu - \dim\ker \OOT. \label{eq:dimus_last_step}
\end{align}
Now we inspect $\ker \OOT$. These are the solutions $(\xv_0, \uv_{\text{f}})$ such that
\begin{subequations}\label{eq:uf_split}
\begin{align}
    \exobsv\xv_0 &= \zero \label{eq:ker-OOT-1} \\
    \exobsv[M]\Am^L\xv_0 + \toep[M]\uv_{\text{f}} &= \zero. \label{eq:ker-OOT-2}
    \end{align}
\end{subequations}
Equation \eqref{eq:ker-OOT-1} imposes $\xv_0\in\ker{\exobsv}$, which equals $\unobsv$ by Lemma~\ref{lem:sufficient-L-for-observability-reachability} since $L>\dim{\Zs}$. Now, Lemma~\ref{lem:sufficient-L-for-observability-reachability}  also gives $\ker\exobsv[L+M] = \unobsv.$ Hence, $\ker\exobsv[L+M] = \ker\exobsv[L] \cap  \ker(\exobsv[M]\Am^L) = \unobsv \cap \ker(\exobsv[M]\Am^L) \iff \unobsv = \unobsv \cap \ker(\exobsv[M]\Am^L)$, which implies that $\ker(\exobsv[M]\Am^L) \supseteq \unobsv$. Thus, $\xv_0 \in\ker{\exobsv} \implies \xv_0 \in \ker(\exobsv[M]\Am^L),$ which means that \eqref{eq:uf_split} holds if and only if 
\begin{subequations}
\begin{align*}
    \exobsv\xv_0 = \zero, \quad 
    \toep[M]\uv_{\text{f}} = \zero.
    \end{align*}
\end{subequations}
These are independent equations, whose solution dimensions are $\dim\unobsv$ and $\dim\ker\toep[M]$, respectively. Hence,
\begin{equation*}
    \dim{\ker \OOT} = \dim{\unobsv}+\dim{\ker{\toep[M]}}.
\end{equation*}
Substitution in \eqref{eq:dimus_last_step} leads to
\begin{align*}
  \dim\Us^\mathrm{fz}_L &= \dim\Vs^\bstar + \zeta_\infty + (L+M)\nu - \dim{\unobsv} - \dim{\ker{\toep[M]}} \\
  &\overset{\text{(i)}}{=} \dim{(\Vs^\bstar/\unobsv)} + L\nu = \zeta - \dim{\unobsv} + \dim{\Rs^\bstar}\\
  &= \zeta - \dim{\unobsv} + \dim{\Rs^\bstar} + L\nu\,,
\end{align*}
in which step (i) follows from $\dim\ker\toep[M] = \zeta_\infty + M\nu$, and the last equality is due to the alternative expression  $\dim\Vs^\bstar =  \dim\Vs^\bstar/\Rs^\bstar + \dim\Rs^\bstar = \zeta + \dim\Rs^\bstar$ by Theorem \ref{thm:zero_count_invariant_subspaces}. For invertible systems, Lemma~\ref{lem:kerT} gives $\nu = \nup - \ny$ in the right-invertible case. Substitution in \eqref{eq:dimus_last_step} yields the desired expression. Finally, when $\Sigma$ left-invertible, $\Rs^\bstar = \{\zero\}$ (Proposition~\ref{prop:invertibility}), thereby concluding the proof.

\subsection{Proof of Proposition~\ref{prop:sufficiency-cond-for-thm:u0_OT}}\label{prf:sufficiency-cond-for-thm:u0_OT}
Since ($\implies$) has already been established in Theorem~\ref{thm:u0_OT}, it remains to prove $(\impliedby)$. Given that $\uv^{\mathrm{fz}}_{[t,t+L-1]}\in\Us^\mathrm{fz}_L$ for all $t\in\Zbb_{\geq 0}$, fixing $t=0$ gives $\uv_{\text{p}}\coloneqq \uv^{\mathrm{fz}}_{[0,L-1]}\in\Us^\mathrm{fz}_L$, implying there exist $\xv_0\in\Vs^\bstar, \uv_{\text{f}}\in \Us^{M}$ satisfying \eqref{eq:u0_split}. Therefore, setting $\xv(0) = \xv_0$ and applying $\uv_{\text{p}}$ leads to $\xv(t)\in\Vs^\bstar$ for $t=0,\dots,L$ and $\yv(t) = \zero$ for $ t = 0,\dots,L-1$ by Lemma~\ref{lem:OT-Vstar} and Assumption~\ref{asmp:sufficient-horizon-L}. It suffices to show that applying the shifted input $\uv_{\text{p}}^\prime\coloneqq\uv^{\mathrm{fz}}_{[1,L]}$ to $\xv(1) = \Am\xv_0 + \Bm\uv^{\mathrm{fz}}(0)$ also results in $\xv(t)\in\Vs^\bstar$ for $t=1,\dots,L+1$ and $\yv(t)=\zero$ for $t = 1,\dots,L$. This is because the same argument can be applied inductively to $\uv^{\mathrm{fz}}_{[2,L+1]}, \uv^{\mathrm{fz}}_{[3,L+2]},\dots$, due to time invariance, while the output remains zero throughout. As a consequence, if the argument holds for $t$, it also holds for $t+1$. Accordingly, we now turn to proving the claim by focusing on the time-window overlap of $(L-1)$-length between $\uv_{\text{p}}$ and $\uv_{\text{p}}^\prime$. Since $\uv_{\text{p}}^\prime\in\Us^\mathrm{fz}_L$ by assumption, there exist $\xv_0^\prime\in\Vs^\bstar, \uv_{\text{f}}^\prime\in \Us^{M}$ satisfying \eqref{eq:u0_split}. Then, we have
\begin{align*}
    \left.
    \begin{aligned}
    \uv_{\text{p}}\text{ satisfies \eqref{eq:u0_past}} &\implies &\exobsv[L-1]\xv(1) + \toep[L-1]\uv^{\mathrm{fz}}_{[1,L-1]}&=\zero\\
    \uv_{\text{p}}^\prime\text{ satisfies \eqref{eq:u0_past}} &\implies &\exobsv[L-1]\xv_0^\prime + \toep[L-1]\uv^{\mathrm{fz}}_{[1,L-1]}&=\zero
    \end{aligned}\right\}\implies \xv(1)-\xv_0^\prime \in \ker{\exobsv[L-1]}=\unobsv\,,
\end{align*}
following from $L-1$ satisfying Assumption~\ref{asmp:sufficient-horizon-L}, since $L>\dim{Z}+1$. Consequently, in order for $\exobsv\xv(1) + \toep\uv_{\text{p}}^\prime=\zero$ to hold, we only need to show
\begin{equation}\label{eq:last-row-equal-to-zero}
    \Cm\Am^{L-1}\xv(1)+ \sum^{L-1}_{i=0}\Mm_i \uv^{\mathrm{fz}}(L-i) =\zero\,.
\end{equation}
In this regard, from $\uv_{\text{p}}^\prime$ satisfying \eqref{eq:u0_past}, we obtain $\sum^{L-1}_{i=0}\Mm_i \uv^{\mathrm{fz}}(L-i) = -\Cm\Am^{L-1}\xv_0^\prime$. Substitution in \eqref{eq:last-row-equal-to-zero} leads to $\Cm\Am^{L-1}\xv(1)+ \sum^{L-1}_{i=0}\Mm_i \uv^{\mathrm{fz}}(L-i) = \Cm\Am^{L-1}(\xv(1)-\xv_0^\prime)=\zero$ due to $\xv(1)-\xv_0^\prime\in\unobsv$ and $\Am$-invariance of $\unobsv$. This establishes that $(\xv(1),\uv_{\text{p}}^\prime)$ satisfies \eqref{eq:u0_past}.  Furthermore, we show \eqref{eq:u0_future} also holds for $(\xv(1),\uv_{\text{p}}^\prime,\uv_{\text{f}}^\prime)$ by the following implications
\begin{align*}
    &\begin{aligned}
    &\uv_{\text{p}}^\prime\text{ satisfies \eqref{eq:u0_future}} \overset{\text{(I)}}{\implies} \exobsv[M]\Am^L\xv_0^\prime + \exobsv[M]\exctrb\uv_{\text{p}}^\prime+\toep[M]\uv_{\text{f}}^\prime=\zero \\
    &\xv_0^\prime-\xv(1) \in\unobsv \overset{\text{(II)}}{\implies} \exobsv[M]\Am^L(\xv_0^\prime-\xv(1))=\zero
    \end{aligned}\\
    &\text{(I) and (II) }\implies \exobsv[M]\Am^L\xv_0^\prime + \exobsv[M]\exctrb\uv_{\text{p}}^\prime+\toep[M]\uv_{\text{f}}^\prime = \exobsv[M]\Am^L(\xv_0^\prime-\xv(1))\\
    &\hspace{2.05cm}\implies \exobsv[M]\Am^L\xv(1) + \exobsv[M]\exctrb\uv_{\text{p}}^\prime+\toep[M]\uv_{\text{f}}^\prime = \zero\,.
\end{align*}
Hence, $(\xv(1),\uv_{\text{p}}^\prime,\uv_{\text{f}}^\prime)$ satisfies \eqref{eq:u0_future} and therefore \eqref{eq:u0_split}, leading to $\xv(t)\in\Vs^\bstar$ for $t=1,\dots,L+1$ and $\yv(t)=\zero$ for $t = 1,\dots,L$. This proves the sufficiency for \eqref{eq:u0}.    

\subsection{Proof of Lemma~\ref{lem:u0_UY}}\label{prf:u0_UY}
By the data equation we have
\begin{align*} \hankel{Y}{0,L+M,N} &= 
\begin{bmatrix}
    \exobsv[L+M] & \toep[L+M,L] & \begin{matrix} \zero \\ \toep[M] \end{matrix}
\end{bmatrix}
\begin{bmatrix}
    \Xm_{0,N-L-M} \\ \hankel{U}{0,L,N-M} \\ \hankel{U}{L,M,N-L}
\end{bmatrix}\\
&=
\left[\begin{array}{cc|c}
    \exobsv[L+M] & \begin{matrix} \zero \\ \toep[M] \end{matrix} & \toep[L+M,L]
\end{array}\right]
\begin{bmatrix}
    \Xm_{0,N-L-M}  \\ \hankel{U}{L,M,N-L} \\ \hankel{U}{0,L,N-M}
\end{bmatrix}    
\end{align*}
The null space of $\hankel{Y}{0,L+M,N}$ is also the null-space for the right-hand side. Therefore, using $(L+M)$-informativity of the data, we can apply Lemma \ref{lem:A+B and preimage} to get
\[
\preim{\toep[]}_{L+M,L}\im{\begin{bmatrix} 
    \exobsv[L+M] & \begin{matrix} \zero \\ \toep[M] \end{matrix}
\end{bmatrix}} 
   = \hankel{U}{0,L,N-M}\ker{\hankel{Y}{0,L+M,N}},
\]
which, by \eqref{eq:u0} of Theorem~\ref{thm:u0_OT}, gives $\Us^\mathrm{fz}_L$.

\subsection{Proof of Lemma~\ref{lem:input-zero-autonomous}}\label{prf:input-zero-autonomous}
Using \cite[Theorem 7.11]{trentelman2002control} and the fact that $\ker{\Dm} \cap \preim{\Bm}\Vs^\bstar = \{\zero\}$ for left-invertible systems (Proposition \ref{prop:invertibility}), we get that any finite-zero input is of the form $\uv^{\mathrm{fz}}(t) = \Fm(\Am+\Bm\Fm)^t\xv(0)$ for some $\xv(0) \in \Vs^\bstar$, where $\Fm \in \mathscr{F}(\Vs^\bstar).$ Moreover, from left-invertibility we infer that $\uv^{\mathrm{fz}}(t)$ is unique for any given $\xv(0)$, irrespective of the choice of $\Fm$.

Next, we prove that $\unobsv$ is invariant under $(\Am+\Bm\Fm)$. Since $\Sigma$ is left-invertible, for every $\xv(0) \in \unobsv,$ the unique input $\uv^{\mathrm{fz}}(t)$ that nullifies $\yv$ is the zero input. Then, for all $t\geq 0$, $\uv^{\mathrm{fz}}(t) = \Fm(\Am+\Bm\Fm)^t\xv(0) = \zero \implies \Fm\xv(0) = \zero \implies \Fm\unobsv = \{\zero\}.$ This implies that $(\Am+\Bm\Fm)\unobsv = \Am\unobsv \subseteq \unobsv.$

Now, since $(\Am+\Bm\Fm)$ renders both $\Vs^\bstar$ and $\unobsv$ invariant, choose respective full-column-rank bases $\Vm$ and $\Omrmbar$ so that $\Vm = \mx{\Vm_\text{o} & \Omrmbar}.$ Then, there exists unique square matrices $\Am_{\zeta}$ and $\Am_{\zeta_{\bar{\text{o}}}}$ such that $(\Am+\Bm\Fm)\Vm = \Vm\Am_{\zeta}$ and $(\Am+\Bm\Fm)\Omrmbar = \Omrmbar\Am_{\zeta_{\bar{\text{o}}}}$. Combining gives the following decomposition of $\Am_\zeta$:
\begin{equation}\label{eq:yet_another_kalman_decomposition}
(\Am+\Bm\Fm)\mx{\Vm_\text{o} & \Omrmbar} = \mx{\Vm_\text{o} & \Omrmbar}\underbrace{\mx{\Am_{\zeta_\text{o}} & \zero \\ \Am_{21} & \Am_{\zeta_{\bar{\text{o}}}}}}_{\Am_\zeta}.
\end{equation}

From invariance, $(\Am+\Bm\Fm)^t\Vm = \Vm\Am_\zeta^t.$ Hence, let $\Cm_{\zeta_\text{o}} \coloneqq \Fm\Vm_\text{o}$ and rewrite $\xv(0) \eqqcolon \Vm\zv' \eqqcolon \Vm_\text{o}\zv + \Omrmbar\zv_{\bar{\text{o}}}$. We get $\uv^{\mathrm{fz}}(t) = \Fm(\Am+\Bm\Fm)^t\xv(0) = \Fm(\Am+\Bm\Fm)^t\Vm\zv' = \Fm\mx{\Vm_\text{o} & \Omrmbar}\Am_\zeta^t\zv'.$ We have already established that $\Fm\Omrmbar = \zero,$ so  $\Fm\mx{\Vm_\text{o} & \Omrmbar}\Am_\zeta^t\zv' = \mx{\Cm_{\zeta_\text{o}} & \zero} \Am_\zeta^t\zv' \linebreak= \mx{\Cm_{\zeta_\text{o}}\Am_{\zeta_{\text{o}}}^t & \zero} \zv' = \Cm_{\zeta_\text{o}}\Am_{\zeta_{\text{o}}}^t\zv$, proving the first expression. 

The expression above enables us to establish that $\Us^\mathrm{fz}_L$ is spanned by \[\Cm_{\zeta_\text{o}}, \Cm_{\zeta_\text{o}}\Am_{\zeta_{\text{o}}}, \Cm_{\zeta_\text{o}}\Am_{\zeta_{\text{o}}}^2, ..., \Cm_{\zeta_\text{o}}\Am_{\zeta_{\text{o}}}^{L-1}.\] Since $\Am_{\zeta_{\text{o}}}$ has size $\dim\Vs^\bstar - \dim\unobsv$ and $\dim\Us^\mathrm{fz}_L = \dim\Vs^\bstar/\unobsv$ for sufficiently large $L$ (by Theorem \ref{thm:u0_OT}), we conclude that $(\Cm_{\zeta_\text{o}}, \Am_{\zeta_{\text{o}}})$ is observable.

Finally, by construction, $\Am_{\zeta_\text{o}}$ is a matrix representation of the restriction of $\Am+\Bm\Fm$ to $\Vs^\bstar/\unobsv.$ As such, $\sigma(\Am_{\zeta_\text{o}}) = \sigma(\Am+\Bm\Fm | \Vs^\bstar/\unobsv) = \sigma(\Am+\Bm\Fm | \Vs^\bstar / (\unobsv + \Rs^\bstar))$, where the last equality comes from Proposition \ref{prop:invertibility}, which gives $\Rs^\bstar = \{\zero\}$ for left-invertible systems. Combining statements (c) and (f) of \cite[Theorem 2]{aling1984nine}\footnote{Here we use the fact that input injection is not needed for zeros up to $\Vs^\bstar$, see \cite[Corollary 1]{aling1984nine}.}, this spectrum is precisely the multiset of invariant zeros of $\Sigma$ excluding the output-decoupling zeros.

\subsection{Proof of Theorem~\ref{thm:dd_zeros}}\label{prf:dd_zeros}
To show existence and uniqueness for $\Um_{[0:L-1]}\Am_{\zeta_\text{o}} = \Um_{[1:L]},$ we show that $\im\Um_{[1:L]} \subseteq \im\Um_{[0:L-1]}$ (existence) and $\Um_{[0:L-1]}$ is f.c.r.~(uniqueness). We begin by the latter.

By Lemma \ref{lem:u0_UY}, $\Um = \Um_{[0,L]}$ is a basis for $\Us^\mathrm{fz}_{L+1}$. Hence, it follows from Theorem~\ref{thm:u0_OT} that $\Um$ is also a basis for all $(L+1)$-long subsequences of all finite-zero input sequences for $\Sigma$. Now assume $\Um_{[0:L-1]}$ is column-rank deficient, i.e., $ \uv_{[0:L-1]} \coloneqq \Um_{[0:L-1]}\zv = \zero$ for some non-zero $\zv$. Since $\Um_{[0,L]}$ is full column rank by construction, we have that $\uv_{[0:L]}\coloneqq\Um_{[0,L]}\zv = [\zero \ \ \uv^\tran(L)]^\tran \neq \zero.$ We show 
that $\uv(L) = \zero$. 

From the construction of $\uv(L)$, the corresponding input trajectory $\uv(t)$ is zero for $t=0,...,L-1$ and, for some $\xv(0)\in\Vs^\bstar$, gives $\yv(t) = \zero$ for $t=0,...,L$. Additionally, by Definition \ref{def:fzero_input}, $\xv(t) \in \Vs^\bstar$ for $t=0,...,L+1$. Since $L$ satisfying Assumption \ref{asmp:sufficient-horizon-L}, $\uv_{[0:L-1]} = \zero$ implies that $\exobsv[L]\xv(0) = \zero \implies \xv(0)\in\unobsv$, meaning $\Cm\Am^{i}\xv(0) = \zero$ for all $i\geq 0$. It also follows that $\xv(L)\in\unobsv$ by $\xv(L) = \Am^L\xv(0)$ and $\Am$-invariance of $\unobsv$. On the one hand, $\yv(L)=\Cm\xv(L)+\Dm\uv(L)=\zero \implies \uv(L)\in\ker{\Dm} \implies \Bm\uv(L)\in\Bm\ker{\Dm}$, following from $\Cm\xv(L)=\Cm\Am^L\xv(0)=\zero$. On the other hand, $\xv(L+1)=\Am\xv(L)+\Bm\uv(L)\in\Vs^\bstar \implies \Bm\uv(L)\in\Vs^\bstar$, since $\Am\xv(L)\in\unobsv\subseteq\Vs^\bstar$ by $\Am$-invariance of $\unobsv$ and Corollary~\ref{corol:kerO-subset-Vstar}. Together, these conditions imply $\Bm\uv(L)\in \Vs^\bstar\cap \Bm\ker{\Dm} =\{\zero\}$ for left-invertible systems by Proposition~\ref{prop:invertibility}, and therefore $\uv(L) \in \ker{\Bm}$. We also established that $\uv(L) \in \ker{\Dm}$, implying $\uv(L)\in\ker{\mx{\Bm^\tran &\Dm^\tran}^\tran}=\{\zero\}$ by the full column rank condition in Proposition~\ref{prop:invertibility}; hence $\uv(L)= \zero$. This proves uniqueness.

Since $\Um_{[0:L-1]}$ is full column rank, we have $\im \Um_{[0:L-1]} = \Us^\mathrm{fz}_{L}$, leading to $\rank{\Um_{[0:L-1]}}=\zeta_{\text{o}}$ by Theorem~\ref{thm:u0_OT}. By time-invariance, any linear combination of $\Um_{[1:L]}$ is a subsequence of $\Us^\mathrm{fz}_{L+1}$ and thus belongs to $\Us^\mathrm{fz}_{L}$. Therefore, $\im\Um_{[1:L]} \subseteq\im\Um_{[0:L-1]}$, establishing existence.

Now that existence and uniqueness have been proven, we have the recursion $\Um_{[t+1]} = \Um_{[t]}\Am_{\zeta_\text{o}}$. As such, since $\Um_{[0:L-1]}$ is f.c.r., the pair $(\Um_{[0]}, \Am_{\zeta_\text{o}})$ is observable; in addition, every finite-zero input of $\Sigma$ satisfies, for $t=0,...,L$, the equation $\uv(t) = \Um_{[0]}\Am_{\zeta_\text{o}}^t\zv$ for some $\zv \in \Rbb^{\zeta_\text{o}}$. Therefore, Lemma \ref{lem:input-zero-autonomous} implies that $\sigma(\Am_{\zeta_\text{o}})$ is the multiset of invariant zeros of $\Sigma$, excluding the output decoupling zeros,  concluding the proof.

\section*{Acknowledgment}
This work was partially supported by the Digital Twin project with project number P18-03 of the research programme TTW-Perspective, and by the project \url{https://doi.org/10.61686/WZNAX74774} of the research programme VENI AES; both projects are (partly) financed by the Dutch Research Council (NWO).

\bibliographystyle{IEEEtran}
\bibliography{mybibfile}

\end{document}